\pdfoutput=1
\documentclass[11pt,a4paper]{article}

\usepackage[utf8]{inputenc}
\usepackage[english]{babel}
\usepackage[margin=2.5cm]{geometry}

\usepackage[normalem]{ulem}
\usepackage{graphicx}
\usepackage{bm}
\usepackage{booktabs}
\usepackage{xcolor}
\usepackage{amsmath}
\usepackage{amssymb}
\usepackage{microtype}
\usepackage{cite}
\usepackage[hidelinks]{hyperref}

\IfFileExists{orcidlink.sty}{\usepackage{orcidlink}}{}
\ifdefined\orcidlink
  \newcommand{\orcid}[1]{\,\orcidlink{#1}}
\else
  \newcommand{\orcid}[1]{\,\textsuperscript{\href{https://orcid.org/#1}{[ORCID]}}}
\fi

\newcommand{\beal}{\begin{align}}
\newcommand{\bean}{\begin{eqnarray}}
\newcommand{\beq}{\begin{equation}}
\newcommand{\eeal}{\end{align}}
\newcommand{\eean}{\end{eqnarray}}
\newcommand{\eeq}{\end{equation}}
\newcommand{\ds}{\displaystyle}

\begin{document}

\begin{center}
{\Large\bfseries Time-dependent population statistics of gravitational-wave driven compact binaries\par}
\vspace{1em}
{\large Vincenzo Pierro$^{1,2,a}$\orcid{0000-0002-6020-5521} and Alessandro D A M Spallicci$^{3,4,5,b}$\orcid{0000-0002-8920-4610}\par}
\vspace{0.8em}
{\footnotesize\itshape
$^1$Dipartimento di Ingegneria (DING), Universit\`a degli Studi del Sannio, Piazza Roma 28, 82100 Benevento, Italy\par
$^2$INFN Sezione di Napoli, Gruppo Collegato di Salerno, Complesso Universitario di Monte S. Angelo, 80126 Napoli, Italy\par
$^3$Laboratoire de Physique et Chimie de l'Environnement et de l'Espace (LPC2E) UMR 7328, Centre National de la Recherche Scientifique (CNRS), 3A Avenue de la Recherche Scientifique, 45071 Orl\'eans, France\par
$^4$Observatoire des Sciences de l'Univers en region Centre (OSUC) UMS 3116, Universit\'e d'Orl\'eans (UO), 1A rue de la F\'erollerie, 45071 Orl\'eans, France\par
$^5$D\'epartement de Physique, Unit\'e de Formation et de Recherche Sciences et Techniques (UFR-ST), Universit\'e d'Orl\'eans (UO), Rue de Chartres, 45100 Orl\'eans, France\par
\vspace{0.4em}
$^a$pierro@unisannio.it, Corresponding author\\
$^b$spallicci@cnrs-orleans.fr\par
}
\vspace{0.6em}
{\small
Accepted in \textit{Classical and Quantum Gravity} (Dec. 2026) --
\href{https://doi.org/10.1088/1361-6382/aeca9b}{\textcolor{blue!70!black}{\underline{https://doi.org/10.1088/1361-6382/aeca9b}}}\par
}
\end{center}
\vspace{0.5em}

\begin{abstract} \footnotesize
We develop a fully time-dependent analytical framework for the statistical evolution of compact binary populations driven by gravitational-wave emission. 
Starting from the non-stationary continuity equation in the period-eccentricity phase space, we derive an exact solution via the method of characteristics, 
exploiting the  solvability in analytic closed-form  of the
Peters--Mathews equations. The population density is expressed as a causal hereditary integral of the formation history, 
while accounting for the compression or dilation of phase-space volume induced by the gravitational-wave--driven inspiral.
Moreover, the framework is extended to the cosmological context to handle redshift and time-dilation effects.
This formulation generalises the current classical steady-state population statistics to arbitrary time-dependent birth-rates 
and finite evolution times, recovering the steady-state solution as the asymptotic limit of the dynamical evolution.
{
Prescribed absorbing boundaries are incorporated self-consistently,
with intrinsic crossing rates expressed as boundary fluxes.
In the illustrative PM benchmark, merger is represented by
absorption at a circular-ISCO reference surface.
}
The resulting analytical propagator provides a computationally efficient
description of the GW-driven transport stage and can serve as a building block
for population models supplied with externally specified astrophysical source
distributions.
We illustrate the formalism with a controlled globular-cluster-inspired
benchmark of equal-mass binary black holes.
\end{abstract}



\section{Introduction}

The detection of gravitational waves (GWs) from compact binary coalescences
\cite{Abbott2016, AbbottR2023} has transformed these systems into precision
astrophysical probes. Establishing a robust connection between their
\emph{formation history} and \emph{observed orbital configurations} is a
central challenge to GW astrophysics. From a theoretical perspective, the
statistical properties of compact binary populations are governed by the
interplay between a source function, encoding the injection of systems into
the relevant orbital domain, and the deterministic orbital decay described by
the Peters--Mathews (PM) equations
\cite{PetersMathews1963, Peters1964}.

Historically, population studies have followed two complementary approaches.
On the one hand, \emph{analytical steady-state models}
\cite{Pierro1996ApJ} provided closed-form expressions for the distribution of
compact binaries under the assumption of a time-independent formation rate and
a stationary regime, reached when the evolution time is sufficiently long for
the transient dependence on the initial population to disappear. On the other
hand, \emph{numerical population synthesis}, such as
\textsc{COSMIC} \cite{Breivik2020}, \textsc{COMPAS}
\cite{TeamCOMPAS2022}, and related approaches
\cite{Spera2019,Eldridge2017}, enables realistic treatments of stellar
evolution and dynamical interactions. Steady-state models become inadequate
when the source history varies on time-scales comparable to the inspiral time,
whereas numerical population calculations may involve substantial
computational cost and sampling noise.

{
Time-dependent population transport has also been studied for
circular binaries. Christian and Loeb \cite{ChristianLoeb2017}
formulated a one-dimensional advection equation in semi-major
axis and obtained solutions for several source prescriptions.
The present construction treats the coupled period--eccentricity
flow, providing an explicit two-dimensional PM propagator
with its phase-space Jacobian and incorporating time-dependent
source and survival histories.
}

In this work, we introduce a \emph{fully time-dependent analytical framework}
for compact binary population statistics. Our approach is based on the
non-stationary continuity equation in the period--eccentricity phase space,
which we solve using the standard method of characteristics.
{
The resulting construction provides an explicit time-dependent propagator for
the two-dimensional Peters--Mathews flow in the $(\mathcal{T},e)$ plane,
combining the exact PM characteristics with their associated
two-dimensional Jacobian and with time-dependent source and survival
histories.
}

{
The transport equation is formulated as a minimal advection--reaction model.
The source $\eta(\mathcal{T},e,t)$ specifies the rate at which systems are
injected into the orbital phase space considered here, while
$\mu(\mathcal{T},e,t)\rho$ represents genuine removal processes. The
deterministic velocity field is supplied by the Peters--Mathews equations.
Environmental interactions that continuously redistribute surviving binaries
in orbital period and eccentricity \cite{Heggie1975} require additional transport terms beyond
this minimal description.
}

By exploiting the closed-form analytical solutions of the PM equations
\cite{Pierro1996NuovoCimento,Pierro2002}, the coupled orbital evolution can be
inverted along the characteristics. The orbital state at injection can
therefore be reconstructed from the current configuration within the
GW-driven transport domain without numerically integrating the PM equations
for each individual trajectory.

The population density $\rho(\mathcal{T},e,t)$ is obtained as a causal
hereditary integral over the source history. The associated two-dimensional
Jacobian accounts for the compression or dilation of phase-space volume along
the deterministic inspiral flow and hence for the accumulation or dilution of
systems along the PM trajectories. The formulation applies at arbitrary finite
evolution times and recovers the classical stationary population statistics as
its long-time limit.

{
Prescribed absorbing boundaries delimit the transport domain,
allowing intrinsic crossing fluxes to be defined directly from
the evolving phase-space density. In the benchmark considered
below, we adopt a constant-period boundary defined by the
circular innermost stable orbit (ISCO) reference scale.
} We also extend the formalism to a cosmological setting, accounting for redshift, time
dilation, and the distinction between source-frame and detector-frame
quantities \cite{Madau2014,Planck2018}.

To illustrate the analytical construction, we apply the framework to a
controlled globular-cluster-inspired benchmark of equal-mass binary black
holes. A separable source prescription is adopted so that the non-stationary
Peters--Mathews transport can be examined while retaining analytical
transparency. The benchmark isolates the GW-driven transport stage from the
preceding binary-formation, encounter, hardening, and decoupling dynamics of
the cluster.

In a realistic astrophysical application, the source distribution may instead
be supplied by a stellar-dynamical or population-synthesis calculation, for
example on a physically motivated decoupling surface beyond which GW emission
dominates the subsequent orbital evolution. Environmental processes that
remain dynamically active inside the propagation domain may be represented by
additional drift, diffusion, or scattering terms.

The closed-form propagator developed here applies to detached
double-compact-object binaries during phases in which the deterministic
orbital evolution is adequately described by the Peters--Mathews equations;
see Ref.~\cite{Blanchet2014LivingRev} for a comprehensive discussion of the
post-Newtonian inspiral regime and its limitations. In dense stellar
environments, the GW-driven transport regime is reached when the inspiral
time-scale becomes shorter than the relevant encounter or hardening
time-scales, or when the binary otherwise becomes dynamically decoupled from
its environment. The final strong-field evolution requires a description
beyond the orbit-averaged Peters--Mathews approximation.

This paper is organised as follows. Section~2 introduces the non-stationary
continuity equation and the PM dynamics. Section~3 presents the Lagrangian
solution via the method of characteristics. Section~4 recovers the steady-state
limit. Section~5 extends the framework to cosmological evolution.
Sections~6 and~7 apply the formalism to the controlled
globular-cluster-inspired benchmark and discuss the resulting phase-space
structure. Conclusions are summarised in Section~8. Detailed derivations are
provided in Appendices~\ref{app:A}, \ref{app:jacobian},
and~\ref{app:cosmo_derivation}. 
{
Lastly, details regarding the numerical implementation, along with the validation of the results through alternative numerical methods, 
are reported in Appendix \ref{app:numerical_checks}.
}

\section{The non-stationary continuity equation}
\label{sec:due}
In this section, we establish the dynamical foundation of the framework. 
We first formulate the statistical evolution of the population as a non-stationary continuity equation in the $(\mathcal{T},e)$ phase space. 
 We then specify the deterministic orbital flow through the PM dynamics, introduce the relevant scaling parameters and invariants, 
 derive the transit time relation, and define the { adopted boundaries of the transport domain}.
 These elements provide the complete transport structure that will be integrated exactly in the next sections.
 
The statistical evolution of a compact binary population in the period-eccentricity plane $(\mathcal{T}, e)$ is governed by a 
\textit{non-homogeneous continuity equation} (or \textit{population balance equation}). 
{
The source $\eta(\mathcal T,e,t)$ is the number of binaries
injected per unit time and per unit orbital phase-space volume
$d\mathcal T\,de$. The removal coefficient $\mu(\mathcal T,e,t)$
is the probability per unit time for a binary already in the
population to be removed by processes such as dynamical
ejections or disruptions in dense stellar systems.}
The source terms are complemented by the deterministic \textit{orbital decay} velocity field $\mathbf{v} = (\dot{\mathcal{T}}, \dot{e})$ due to GW emission.

Under a time-dependent formation and survival history, the population density $\rho(\mathcal{T}, e, t)$ satisfies:
\begin{equation}
    \frac{\partial \rho}{\partial t} + \nabla \cdot (\rho \mathbf{v}) = \eta(\mathcal{T}, e, t) - \mu(\mathcal{T}, e, t) \rho~,
    \label{eq:equaz1}
\end{equation}
where $\nabla = \left({\ds \frac{\partial}{\partial {\mathcal {T}}}, \frac{\partial}{\partial e}}\right)$, $\eta$ is derived from the population synthesis, {\it e.g.}, \textsc{Cosmic}, while $\mu$ from the phenomenological power-laws    
\cite{Wasserman1991, Heggie2003}. Here, $t$ is the time, and the overdot denotes differentiation with respect to it. 
By expanding the divergence operator, the continuity equation can be recast into the \textit{advection-reaction form}, which is more suitable for integration via the method of characteristics:
\begin{equation}
    \frac{\partial \rho}{\partial t} + \mathbf{v} \cdot \nabla \rho = \eta
    - \rho (\nabla \cdot \mathbf{v} + \mu)~.
    \label{eq:advection_reaction}
\end{equation}

In this representation, the term $-\rho(\nabla \cdot \mathbf{v} + \mu)$ describes the local density change due to the divergence of the
deterministic flow and population \textit{depletion} due to stochastic disruption.

This formulation ensures that the density at any point is the result of systems that have both evolved into that orbital configuration and survived the hazards of their environment.

{
Equation~\eqref{eq:equaz1} represents the minimal transport model considered in the present
work. More general environmental processes can be incorporated within the same
population-balance viewpoint. Effective injection or re-injection processes may
be represented through a generalized source term, whereas interactions that
continuously redistribute binaries in the $(\mathcal{T},e)$ plane would require
additional transport terms. Depending on the physical regime, these may take
the form of environmental drift or diffusion, or of a non-local gain--loss
scattering operator. Such extensions lead in general to an
integro-differential transport problem and are not included in the analytical
Peters--Mathews benchmark developed here.
}

Proceeding to an explicit solution of Eq. \eqref{eq:advection_reaction}, we must now specify the deterministic velocity field 
$\mathbf{v}$ governing the orbital decay.

\subsection{The standard Peters--Mathews formalism}
\label{sec:standard_PM}

For evaluating the transport term in the continuity equation, we require a physical model for the binary evolution.
In the General Relativity (GR) weak-field limit, the inspiral of a compact binary is driven by the emission of gravitational radiation, 
which carries away orbital energy and angular momentum. 
According to the celebrated quadrupole approximation applied to a binary system,  
the secular decay of the semi-major axis $a$ and eccentricity $e$ for a system with component masses $M_1$ and $M_2$ is governed by the coupled differential equations in the PM model \cite{Peters1964}:

\begin{equation}
    \left\langle \frac{da}{dt} \right\rangle = - \frac{64}{5} \frac{G^3 M_1 M_2 (M_1+M_2)}{c^5 a^3} f(e) \,,
    \label{eq:PM_a}
\end{equation}

\begin{equation}
    \left\langle \frac{de}{dt} \right\rangle = - \frac{304}{15} \frac{G^3 M_1 M_2 (M_1+M_2)}{c^5 a^4} g(e) \,,
    \label{eq:PM_e}
\end{equation}
where $c$ is the speed of light in the vacuum, and the brackets denote an average over one orbital period, 
implying that the radiative and non-radiative reaction orbital corrections occur on a time scale (much) larger than the orbital period. 
Otherwise put, the PM model fails i) during the final fast circular orbits, where the adiabatic approximation ceases to be valid, and ii) in the extreme eccentricity limit ($e \to 1$), where the large periastron velocities and burst-like emission compromise both the slow-motion assumption and the orbit-averaged treatment underlying the PM formalism.

The functions $f(e)$ and $g(e)$ are enhancement factors 
that account for the increased emission efficiency at periastron for eccentric orbits.
\noindent The explicit forms of the enhancement functions $f(e)$ and $g(e)$ are:
\begin{align}
    f(e) &= \left(1 + \frac{73}{24}e^2 + \frac{37}{96}e^4\right)(1-e^2)^{-7/2}, \\
    g(e) &= e \left(1 + \frac{121}{304}e^2\right)(1-e^2)^{-5/2}.
\end{align}

Equation~\eqref{eq:PM_a} shows that the GW emission causes the orbit to shrink ($\dot{a}<0$), while Eq.~\eqref{eq:PM_e} indicates a concurrent circularisation ($\dot{e}<0$), 
as radiation is most intense when the bodies are closest. As just mentioned, shrinking and circularisation are slower for extreme mass ratios, as follows directly from the common factor $M_1 M_2 (M_1+M_2)$ in Eqs.~\eqref{eq:PM_a}--\eqref{eq:PM_e}.

{
For population statistics, the orbital period $\mathcal T$
provides a direct link to the frequencies of the emitted GW
harmonics, $f_n=n/\mathcal T$. In particular, the second harmonic
has frequency $f_2=2/\mathcal T$ and is dominant in the circular
limit \cite{Pierro2001}.
}

By applying Kepler’s third law, $\mathcal{T}^{2}\propto a^{3}$, the radial decay $\dot{a} \sim a^{-3}$ is directly translated into a period decay 
$\dot{\mathcal{T}} \sim \mathcal{T}^{-5/3}$, naturally motivating a formulation in terms of the orbital period, 
as originally adopted in \cite{Pierro1996NuovoCimento}.

\subsection{Peters-Mathews dynamics, physical constants and scaling}

Following the formalism of PM \cite{Peters1964, Pierro1996NuovoCimento}, the orbital evolution ~\eqref{eq:PM_a} and ~\eqref{eq:PM_e} 
can be recast in terms of the period $\mathcal{T}$, eccentricity $e$, and time $t$. 
For a binary system with companion masses $M_1$ and $M_2$, the dynamical equations are:
\begin{equation}
\begin{cases}
    \dfrac{d\mathcal{T}}{dt} = - \alpha(\Theta) \, \mathcal{T}^{-5/3} f(e)~, \\[12pt]
    \dfrac{de}{dt} = - \dfrac{19}{18} \, \alpha(\Theta) \, \mathcal{T}^{-8/3} g(e)~.
\end{cases}
\label{eq:PM_dimensionless}
\end{equation}

The coupling coefficient $\alpha$ anchors the dynamical flow to the physical parameters of the binary system. It is defined in terms of  $\Theta$, 
which encapsulates the dependence on the component masses and fundamental constants:
\begin{equation}
    \alpha(\Theta) = \frac{48}{5} \pi  \Theta^{5/3}~.
\end{equation}

The parameter (gravitational time-scale having time dimensions) $\Theta$ is a fundamental constant of the specific mass pair, defined as:
\begin{equation}
    \Theta = \frac{\pi r_g}{c} (1 - \Delta^2)^{3/5}~,
\end{equation}
where $r_g = 2G(M_1+M_2)/c^2$ is the Schwarzschild--Droste radius \cite{Schwarzschild-1916,Droste-1917,Rothman-2002} of the total mass and $\Delta = |M_1 - M_2|/(M_1 + M_2)$ is the mass asymmetry parameter. Once more, in the extreme mass-ratio limit $M_2/M_1 \to 0$ one finds $\Delta \to 1$ and thus $\Theta \to 0$, implying a reduced coupling and slower orbital evolution.

For a binary with initial period $\mathcal{T}_0$, we define the auxiliary dimensionless parameter $\chi_0$, which relates the period to the gravitational radius:
\begin{equation}
    \chi_0 = \frac{c \mathcal{T}_0}{\pi r_g}~.
\end{equation}

This scaling factor is useful to define the circular coalescence time $T_c$, {\it i.e.}
 the time to coalescence for a system born with $e_0=0$ and period $\mathcal{T}_0$:
\begin{equation}
    T_c = \frac{5}{128\pi} \frac{\chi_0^{5/3}}{1 - \Delta^2} \mathcal{T}_0~.
    \label{eq:Tcfisico}
\end{equation}

This expression for $T_c$  corresponds to the standard circular lifetime as defined in \cite{Peters1964}, here explicitly re-parametrised 
to maintain consistency with the  PM flow used in \cite{Pierro1996NuovoCimento}.

\subsection{The adiabatic invariant (Geometric constraint)}

As established in \cite{Pierro1996NuovoCimento}, the trajectories in the $(\mathcal{T}, e)$ plane satisfy the invariant: 
\begin{equation}
C = \mathcal{T}^{8/3}/\gamma(e)~. 
\label{eq:eqC}
\end{equation}

Thus, the birth period $\mathcal{T}_0$ is uniquely related to the current period $\mathcal{T}$ and the eccentricity evolution by:
\begin{equation}
    \mathcal{T}_0 = \mathcal{T} \left[ \frac{\gamma(e_0)}{\gamma(e)} \right]^{3/8},
    \label{eq:invariant}
\end{equation}
where $\gamma(e)$ is the auxiliary function \cite{Pierro1996NuovoCimento}, defined as:
\begin{equation}
    \gamma(e) = e^{48/19} (1 - e^2)^{-4} \left(1 + \frac{121}{304}e^2\right)^{3480/2299}.
\end{equation}

\subsection{The time-of-flight (Temporal constraint)}

Following the exact solution of the PM equations as derived in \cite{Pierro1996NuovoCimento}, the transit time $T_t$ required for a system to evolve from its birth state $(\mathcal{T}_0, e_0\neq 0)$ to its current observed state $(\mathcal{T}, e)$ is given by:
\begin{equation}
T_t(e_0,e) = \frac{5}{128\pi} {\Theta}^{-5/3} \frac{\mathcal{T}^{8/3}}{\gamma(e)} \left[ \Gamma(e_0^2) - \Gamma(e^2) \right]~.
\label{eq:timeevo}
\end{equation}

The fraction in Eq.~\eqref{eq:timeevo} includes the adiabatic invariant 
$C = \mathcal{T}_0^{8/3}/\gamma(e_0) = \mathcal{T}^{8/3}/\gamma(e)$, which remains constant throughout the evolution. 
By using this invariance, Eq. (\ref{eq:timeevo}) can also be written in the form:
\begin{equation}
T_t(e_0,e)  = {\displaystyle \frac{T_c}{\gamma(e_0)}} [\Gamma(e_0^2) - \Gamma(e^2)]~,
\end{equation}
where $T_c$ is the circular lifetime defined above. 
{ Direct substitution of $e_0=0$ into the eccentric
parameterisation of Eq.~\eqref{eq:timeevo} is singular.
Its continuous circular limit along the PM characteristics
recovers the circular orbital evolution and the corresponding
lifetime $T_c$ given by Eq.~\eqref{eq:Tcfisico}.}

The function $\Gamma(x)$ is the monotonic increasing function related to the trajectory primitive defined as:
\begin{equation}
\Gamma(x) = x^{24/19} F_1 \left( \frac{24}{19}, \frac{3}{2}, -\frac{1181}{2299}, \frac{43}{19}; x, -\frac{121}{304} x \right)~,
\end{equation}
where $F_1$ is the Appell hypergeometric function of two variables \cite{PrudnikovVol3}. This exact analytical representation, first established for binary systems in 
\cite{Pierro1996NuovoCimento, Pierro2002}, is corroborated by modern computational frameworks that allow  efficient numerical evaluation 
and analytic continuation across the entire phase space \cite{Bera2025}.
Since $\Gamma(x)$ is a strictly increasing function, for any birth eccentricity $e_0 > e$, the transit time is correctly positive, 
mapping the current state to a unique birth epoch $t_{birth} = t - T_t$ in the past.

\subsection{Domain boundaries and the merger rate}

{
The evolution governed by Eq.~\eqref{eq:equaz1} is formulated
within a prescribed phase-space domain $\mathcal D$.
For the controlled PM benchmark, we adopt a fixed absorbing
boundary at $\mathcal T=\mathcal T_{\rm ISCO}$. This provides
a simple reference surface for examining the time-dependent
transport and its associated crossing flux. The reference period
is defined using the circular Schwarzschild--Droste ISCO radius,
$r_{\rm ISCO}=6GM_{\rm tot}/c^2$, where
$M_{\rm tot}=M_1+M_2$.
The strong concentration of the benchmark crossing population
at very small eccentricities further motivates the use of a
circular reference scale for this illustrative calculation.

Eccentricity-dependent separatrices are well established in the
Schwarzschild test-particle problem
\cite{CutlerKennefickPoisson1994}, and the approach to the
separatrix has been further investigated analytically in recent
small-mass-ratio studies \cite{LhostCompere2025}.
Incorporating a termination surface consistent with the orbital
eccentricity, mass ratio, and the magnitudes and orientations
of the component spins would be a natural extension for more
realistic population calculations.
Here, the fixed boundary defines the adopted benchmark domain
$\mathcal T>\mathcal T_{\rm ISCO}$, with
}
\begin{equation}
    \mathcal T_{\rm ISCO}
    =
    2\pi\sqrt{\frac{r_{\rm ISCO}^3}{GM_{\rm tot}}}
    =
    \frac{12\sqrt{6}\pi GM_{\rm tot}}{c^3}~.
    \label{eq:T_isco}
\end{equation}

{
The adopted boundary is absorbing: systems are removed from
the transported population when they cross
$\mathcal T=\mathcal T_{\rm ISCO}$. The PM velocity field points
outwards from $\mathcal D$ at this surface. We extend the
population density by zero outside the open transport domain:
}
\begin{equation}
    \rho(\mathcal T,e,t)=0
    \qquad\text{for}\qquad
    \mathcal T\leq\mathcal T_{\rm ISCO}.
\end{equation}

{
The intrinsic rate of removal through this boundary is obtained
from the interior trace of the population density:
}
\begin{equation}
    \mathcal R_{\rm merger}(t)
    =
    \int_0^1
    \left[
        \rho(\mathcal T,e,t)
        \left|\frac{d\mathcal T}{dt}\right|
    \right]_{\mathcal T\to\mathcal T_{\rm ISCO}^{+}}
    de~.
    \label{eq:merger}
\end{equation}

{
Here, $\mathcal R_{\rm merger}$ denotes the intrinsic
boundary-crossing rate of the PM benchmark, in which absorption
at the adopted surface represents merger.
A prediction for the detected event rate additionally requires
an astrophysical population model and the appropriate
cosmological and detector-selection weights.

This flux accounts for systems removed at the adopted absorbing
boundary in the population balance.
} 
\section{Integration via the method of characteristics}
In this section, we derive the exact time-dependent solution of the non-stationary continuity equation introduced in Section \ref{sec:due}. 
The method of characteristics allows the transport equation to be reduced to evolution along deterministic PM trajectories in phase space.
 We first construct the Lagrangian (hereditary) representation of the density and identify the associated two-dimensional Jacobian of the flow (Section \ref{sec:trepuno}), 
 and then obtain a computationally convenient formulation in terms of the birth eccentricity (Section \ref{sec:trepdue}).

The solution to the non-stationary continuity equation is obtained by applying the method of characteristics \cite{EvansPDE, CourantHilbert}. In this framework, the evolution of the population density 
is tracked along the characteristic curves of the Partial Differential Equation (PDE), which corresponds physically to the deterministic orbital trajectories defined by the PM equations. 

The trajectory of a binary system in the $(\mathcal{T}, e)$ plane is constrained by the adiabatic invariant $C$ introduced in Eq. (\ref{eq:eqC}). 
The existence of this invariant implies that the birth period $\mathcal{T}_0$ is uniquely determined by the current state $(\mathcal{T}, e)$ and the eccentricity at birth $e_0$,
as shown in Eq. (\ref{eq:invariant}).
By using this property of the PM differential system, a rigorous derivation of the time-dependent density starting from the Euler-Jacobi theorem is provided in Appendix \ref{app:A}.

\subsection{Lagrangian representation and the 2D Jacobian}
\label{sec:trepuno}

The population density at time $t$ is the cumulative result of all systems born at previous times $t-\tau$
that have evolved into the point $(\mathcal{T}, e)$ and survived the hazards of their environment. 
We assume that there exists an initial formation time $t_{start}$ such that $\rho(\mathcal{T}, e, t_{start}) = 0$ (see Appendix \ref{app:A}).
This is expressed by the generalised hereditary integral:
\begin{equation}
    \rho(\mathcal{T}, e, t) = \int_{0}^{t-t_{start}} \eta(\mathcal{T}_0, e_0, t-\tau) \left| 
    \det \frac{\partial(\mathcal{T}_0, e_0)}{\partial(\mathcal{T}, e)} \right| \mathcal{P}_{surv}(\tau; \mathcal{T}, e) d\tau~.
    \label{eq:partenza}
\end{equation}

In this integral representation, $\tau$ acts as the independent variable. For a fixed observed state $(\mathcal{T}, e)$, the birth eccentricity $e_0$ 
is implicitly determined by the specific look-back time $\tau$ via the time-of-flight relation \eqref{eq:timeevo},
which in turn fixes the birth period $\mathcal{T}_0$ through the adiabatic invariant:
\begin{subequations}
\begin{align}
    \tau &= \frac{5}{128\pi} \Theta^{-5/3} \frac{\mathcal{T}^{8/3}}{\gamma(e)} \left[ \Gamma(e_0^2) - \Gamma(e^2) \right], \label{eq:tau_implicit} \\
    \mathcal{T}_0 &= \mathcal{T} \left[ \frac{\gamma(e_0)}{\gamma(e)} \right]^{3/8}.
    \label{eq:T0_dependent}
\end{align}
\end{subequations}

The look-back time $\tau$ corresponds to the transit time $T_t$ defined in Eq.~\eqref{eq:timeevo}, evaluated backwardly from the observed 
configuration to the birth state. 
In the Lagrangian formulation, $\tau$ is adopted as the integration variable in the hereditary integral \eqref{eq:partenza}, which motivates the explicit notation change.

Equation \eqref{eq:tau_implicit} must be inverted to retrieve the birth eccentricity $e_0(\tau)$ corresponding to the integration instant, which is then substituted into Eq. \eqref{eq:T0_dependent} to reconstruct the initial orbital period.

Finally, in Eq. \eqref{eq:partenza} $\mathcal{P}_{surv}(\tau; \mathcal{T}, e)$ is the \textit{survival probability}, representing the probability that a system born at look-back time $\tau$ has not been disrupted or ejected before reaching the state $(\mathcal{T}, e)$. As derived in Appendix \ref{app:A}, it is given by:
\begin{equation}
    \mathcal{P}_{surv}(\tau; \mathcal{T}, e) = \exp \left( - \int_{0}^{\tau} \mu\left[ \mathcal{T}(t'), e(t'), t-t' \right] dt' \right)~,
\end{equation}
where $t'$ parametrises the trajectory along the characteristic curve: the integration runs from the observed state $(\mathcal{T}, e)$ at $t'=0$, back to the initial birth state $(\mathcal{T}_0, e_0)$ at $t'=\tau$. Analogous to Eqs. \eqref{eq:tau_implicit}--\eqref{eq:T0_dependent}, $t'$ uniquely identifies the intermediate orbital state $(\mathcal{T}(t'), e(t'))$ along the past trajectory.

The inverse Jacobian determinant $J^{-1}$ accounts for the evolution of the 2D phase-space volume (see Appendix \ref{app:jacobian} for a detailed derivation). 
For the PM flow, it is given by:
\begin{equation}
    \left| \det \frac{\partial(\mathcal{T}_0, e_0)}{\partial(\mathcal{T}, e)} \right| = \frac{\mathcal{T}_0}{\mathcal{T}} \frac{\dot{e}(\mathcal{T}_0, e_0)}{\dot{e}(\mathcal{T}, e)} = \left[ \frac{\gamma(e_0)}{\gamma(e)} \right]^{-5/8} \frac{g(e_0)}{g(e)}~.
    \label{eq:iacobiano}
\end{equation}

Substituting this into the integral form, the Lagrangian solution in look-back time becomes:
\begin{equation}
    \rho(\mathcal{T}, e, t) = \frac{\gamma(e)^{5/8}}{g(e)} \int_{0}^{t-t_{start}} \eta\left( \mathcal{T}_0(e_0), e_0, t-\tau \right) \frac{g(e_0)}{\gamma(e_0)^{5/8}} \mathcal{P}_{surv}(\tau; \mathcal{T}, e) d\tau~,
\label{eq:integral_tau_correct}
\end{equation}
where $e_0$ is the unique solution to the temporal inversion of Eq. (\ref{eq:timeevo}).

\subsection{Final solution in birth eccentricity}
\label{sec:trepdue}

By transforming the integration variable from the transit-time $\tau$ to birth eccentricity $e_0$ ($d\tau = de_0 / |\dot{e}_0|$), the term $|\dot{e}(\mathcal{T}_0, e_0)|$ from the Jacobian is cancelled, leading to a more computationally efficient and analytically transparent form:
\begin{equation}
    \rho(\mathcal{T}, e, t) = \frac{1}{\gamma(e)^{3/8} |\dot{e}(\mathcal{T}, e)|} \int_{e}^{e_{max}} \eta \big( \mathcal{T}_0, e_0, t - \tau(e_0) \big) [\gamma(e_0)]^{3/8} 
    \mathcal{P}_{surv}(\mathcal{T},e, e_0) \, de_0~,
\label{eq:integral_e0_explicit}
\end{equation}
where the survival probability along the orbital trajectory is now expressed in terms of eccentricity:
\begin{equation}
\mathcal{P}_{surv}(\mathcal{T},e, e_0) = \exp \left( - \frac{15}{152\pi} {\Theta}^{-5/3} \frac{\mathcal{T}^{8/3}}{\gamma(e)} \int_{e}^{e_0} 
\frac{\mu(\mathcal{T}(x), x, t-\Delta\tau(x;e)) \gamma(x)}{g(x)} dx \right)~.
\label{eq:eq23}
\end{equation}

In Eqs. (\ref{eq:integral_e0_explicit},\ref{eq:eq23}), $\tau(e_0)$ represents the total look-back time, {\it i.e.} $T_t(e_0,e)$, 
the transit-time to the formation of the binary, whereas $\Delta \tau(x; e)$ denotes the time elapsed since the system passed through the 
intermediate eccentricity state $x$ along its deterministic trajectory, {\it i.e.} the function $T_t(x,e)$.

This parameterisation circumvents the need to numerically invert the time-of-flight relation Eq. (\ref{eq:tau_implicit}) at every integration step. 

Expanding the pre-factor in Eq. \eqref{eq:integral_e0_explicit}, and using the physical parameter $\Theta$ via the PM equations (\ref{eq:PM_dimensionless}), the final explicit solution is:
\begin{equation}
    \rho(\mathcal{T}, e, t) = \frac{15}{152\pi} \Theta^{-5/3} \mathcal{T}^{8/3} 
    \frac{h(e)}{\gamma(e)} \int_{e}^{e_{max}} \eta(\mathcal{T}_0, e_0, t-\tau(e_0)) \gamma(e_0)^{3/8} \mathcal{P}_{surv}(\mathcal{T},e, e_0) \, de_0~,
\label{eq:final_rho_explicit}    
\end{equation}
where $h(e)$ is the auxiliary function defined as $h(e) = e^{11/19} ( 1 + {\displaystyle \frac{121}{304}}e^2 )^{-124/2299}$. The upper integration limit is the causal horizon $e_{max}$, determined by the finite available look-back time:
\begin{equation}
t - t_{\rm start}
=
\frac{5}{128\pi}\Theta^{-5/3}
\frac{\mathcal{T}^{8/3}}{\gamma(e)}
\left[
\Gamma(e_{\max}^2)-\Gamma(e^2)
\right]~.
\label{eq:causal_horizon}
\end{equation}
Equation \eqref{eq:final_rho_explicit} confirms that the current density is the path integral of the formation history, weighted by the 2D Jacobian of the trajectories and filtered by the survival probability. This result provides the exact non-stationary and non-conservative generalisation of the statistics first presented in \cite{Pierro1996ApJ}, establishing a rigorous link between binary birth-rates, dynamical depletion, and observable population distributions.
A detailed derivation of the results collected in this section is presented in Appendix~\ref{app:A}.
\section{Consistency with the steady-state limit}
An essential consistency check of the present non-stationary framework is the recovery of the steady-state statistics \cite{Pierro1996ApJ} as an asymptotic limit. The robustness of the formulation is therefore assessed by considering a time-invariant birth-rate $\eta(T,e)$ and the long-time behaviour of the solution.

Physically, the full time-dependent density contains a transient component associated with the initial formation history. As time progresses, this transient contribution is progressively erased by the deterministic orbital evolution and depletion processes. In the limit $t \to \infty$, the system loses memory of its initial conditions and relaxes toward a 
stationary regime.
In this regime, the population reaches a statistical equilibrium where the constant source term is balanced by the combined flux of orbital decay and dynamical removal.

As $t \to \infty$, the causality horizon $e_{max}$ tends to the physical limit of the distribution ($e_{max} \sim 1$). For recovering the exact analytical result of \cite{Pierro1996ApJ}, we  must consider the \textit{conservative limit} where the environmental depletion is negligible ($\mu \to 0$, and thus $\mathcal{P}_{surv} \to 1$). In this case, Eq. \eqref{eq:final_rho_explicit} reduces to the following stationary density:
\begin{equation}
    \rho_{\infty}(\mathcal{T}, e) = \frac{15}{152\pi} {\Theta}^{-5/3} \mathcal{T}^{8/3} \frac{h(e)}{\gamma(e)} \int_{e}^{1} \eta \big( \mathcal{T}_0(x), x \big) \gamma(x)^{3/8} \, dx~.
\label{eq:steady_state_recovery}
\end{equation}

Using the identity $h(e)/\gamma(e) = [g(e)\gamma(e)^{3/8}]^{-1}$ established in \cite{Pierro1996ApJ}, Eq. \eqref{eq:steady_state_recovery} recovers exactly the analytical 
expression provided by Eq. (7) of the work \cite{Pierro1996ApJ}. 

This formal correspondence confirms that the current Lagrangian solution is the exact non-stationary extension of the established steady-state statistics.
It is important to emphasise that the solution in \cite{Pierro1996ApJ} was derived under the assumption of a conservative population balance,
where every system born is eventually destined to merge. 
In the present framework, a stationary state $\partial \rho / \partial t = 0$ is still achieved for $t \to \infty$ even when $\mu \neq 0$, 
provided that the birth and removal rates are time-independent; 
however, the resulting equilibrium distribution is attenuated by the survival probability $\mathcal{P}_{surv}$, 
reflecting a more realistic {\it leaky} population where environmental hazards prune the density of long-lived systems.

The primary advancements of the present framework over the previous stationary models are:
\begin{itemize}
    \item \textit{Causality:} the integration limit is determined by the finite age of the host environment ($e_{max} < 1$), preserving the causal structure of the population and correctly modelling young or recently formed clusters.
    \item \textit{Non-Conservative dynamics:} the inclusion of the sink term $\mu(\mathcal{T}, e, t)$ allows for
     the modelling of binaries in hostile environments, such as Galactic GCs, where the dynamical ejections or disruptions compete with the GW-driven inspiral.
\end{itemize}
Moreover, the explicit factorisation of the characteristic timescale $\Theta^{-5/3}$ provides a rigorous separation between the orbital geometry and the evolution rate. 
Crucially, the deterministic trajectories in the $(\mathcal{T}, e)$ phase space are governed by the adiabatic invariant $C$, which is independent of the component masses. 
This implies that the \textit{geometric flow} is universal for all compact binaries.
The physical properties of the specific system (encoded in $\Theta$) enter solely as an algebraic rescaling factor for the evolution speed along these fixed tracks. 
This property allows the framework to be directly integrated into large-scale population synthesis codes: the universal geometric solution is computed once, and the specific formation history of any binary is mapped simply by scaling the look-back time $\tau \propto \Theta^{-5/3}$, without the need to numerically re-integrate the PM 
differential equations for distinct mass pairs.

As final remark, we note that while the existence of a time-asymptotic steady state was an {\it ansatz} in \cite{Pierro1996ApJ}, in the present framework it emerges naturally as the dynamical attractor of the continuity equation. This provides a rigorous physical foundation for steady-state approximations while simultaneously defining the limits of validity.

\section{Cosmological evolution and the redshift corrections}
\label{sec:cosmological}

While the mathematical framework developed in the previous sections describes the population evolution in the local reference frame, 
we step further towards a treatment including the universe expansion.
This extension proceeds in three steps: first, we establish the appropriate scaling relations between source and observer frames; 
second, we formulate a causal rewind logic linking detector-frame observables to the intrinsic formation epoch; third, we derive the resulting redshift-dependent population density.
 Crucially, we clarify that the calculated distribution represents a conditional density evaluated at a fixed redshift, serving as the necessary building block for subsequent integrations over the cosmological volume.
 
To this end, we distinguish between the \textit{source frame} (subscript $s$), where stellar evolution occurs, 
and the \textit{observer frame} (subscript $obs$), where signals are detected.
We explicitly account for the cosmological redshift $z$, which dilates physical time-scales and shifts observed frequencies.
The Lagrangian formalism is accordingly extended  by mapping the intrinsic birth-rate and orbital dynamics onto the observable phase space $(\mathcal{T}_{obs}, e)$.
Throughout this section, $\rho(\mathcal{T}_{obs}, e, t_{obs} | z)$ denotes the conditional population density at fixed redshift. 
Cosmological volume factors and redshift integration are applied only when computing observable merger rates.
In Appendix \ref{app:cosmo_derivation}, a detailed derivation of the cosmological scaling is reported.

\subsection{Physical scaling and time dilation}

The birth-rate $\eta_s(\mathcal{T}_{0,s}, e_0, t_s)$ represents the \textit{intrinsic} production rate of systems in the source frame, defined as a density:
\begin{equation}
    \eta_s = \frac{d^3 N}{dt_s \, d\mathcal{T}_{0,s} \, de_0}~,
\end{equation}
where $dt_s$ and $d\mathcal{T}_{0,s}$ are local intervals. Due to cosmic expansion, an observer at $z=0$ perceives these intervals as dilated by $(1+z)$. Consequently, the \textit{observed} rate is reduced by a factor of $(1+z)^2$:
\begin{equation}
    \eta_{obs} = \frac{\eta_s}{(1+z)^2}~.
\end{equation}

Similarly, the orbital evolution measured by the system age $\tau_s$ (look-back time) is determined by the PM equations using the source masses $M_{1,s}$, $M_{2,s}$ 
and the gravitational time-scale $\Theta_s$. From the observer perspective, this evolution appears in {\it slow motion},
 with the observed drift velocity reduced to $\dot{e}_{obs} = \dot{e}_s / (1+z)$.

\subsection{The Lagrangian ``rewind'' logic at redshift \texorpdfstring{$z$}{z}}

{
For a source population at redshift $z$ and a given detector-frame
state $(\mathcal T_{\rm obs},e)$, we follow a causal
\textit{rewind} procedure to reconstruct the conditions at
injection into the GW-driven transport domain.
}

First, we define the \textit{cosmic time} $t_s(z)$, which represents the age of the universe at a given redshift $z$. 
According to the standard flat Lambda Cold Dark Matter ($\Lambda$CDM) model \cite{Peebles1993},  this is given  by:
\begin{equation}
    t_s(z) = \frac{1}{H_0} \int_{z}^{\infty} \frac{dz'}{(1+z') \sqrt{\Omega_m(1+z')^3 + \Omega_\Lambda}}~.
    \label{eq:ventinove}
\end{equation}

While Eq. (\ref{eq:ventinove}) governs the cosmic history, binary dynamics and gravitational wave propagation within standard GR, multi-messenger 
studies comparing the merger times with electromagnetic counterparts would require accounting for potential dispersive delays 
due to plasma propagation or non-zero photon mass~\cite{bonetti-dossantosfilho-helayelneto-spallicci-2017, bonetti-dossantosfilho-helayelneto-spallicci-2018, Dib-HelayelNeto-Spallicci-2026}.

The numerical values of the cosmological parameters entering Eq. (\ref{eq:ventinove}) can be found in the specialised literature, {\it e.g.}, \cite{Planck2018,pippo}. 
These values are extensively discussed in the community \cite{Hubble,Verde2019,Spallicci}, and their precise determination remains the subject of an ongoing debate.
In the present work, however, these parameters do not enter the numerical simulations; thus, their specific values are irrelevant to the results presented here.

{
The epoch $t_{birth,s}$ denotes injection into the GW-driven
transport domain. Here, ``birth'' refers to entry into the
transported population. Any preceding stellar or environmental
evolution is incorporated into the prescribed injection history.
For a system observed at redshift $z$, the source-frame PM
transit time $\tau_s$ connects injection to observation through:}
\begin{equation}
    t_{birth,s} = t_s(z) - \tau_s~.
\end{equation}

{
Causality requires $t_{birth,s}\geq t_{start,s}$, where
$t_{start,s}$ is the onset of the prescribed injection history
into the GW-driven transport domain.
}
The causal mapping is then summarised by the following steps:

\begin{enumerate}
    \item \textit{Identify the local time:} calculate the age of the universe at the source redshift, $t_s(z)$.
    \item \textit{Map to the source frame:} convert the observed period to the physical period at the source, that is $\mathcal{T}_s = \mathcal{T}_{obs}/(1+z)$.
    \item \textit{Calculate the {\it in-situ} decay:} for any birth eccentricity $e_{0,s}$, use the PM equations with the intrinsic source masses $M_{1,s}$ and $M_{2,s}$, where $M_{i,s} = M_{i,obs}/(1+z)$, to find the physical look-back time $\tau_s$ spent in transit, as defined by Eq. \eqref{eq:timeevo}. These masses determine the source-frame characteristic time-scale:
    \begin{equation}
        \Theta_s = \frac{\pi r_{g,s}}{c} (1 - \Delta^2)^{3/5}~,
    \end{equation}
    where $r_{g,s} = 2G(M_{1,s}+M_{2,s})/c^2$ is the Schwarzschild--Droste radius calculated from the intrinsic masses.
    \item { \textit{Locate the injection epoch:} determine $t_{birth,s}=t_s(z)-\tau_s$.}
    \item { \textit{Evaluate the source term:} evaluate the intrinsic injection density at that epoch using source-frame parameters, $\eta_s(\mathcal T_{0,s},e_0,t_{birth,s})$.
}
\end{enumerate}

\subsection{The synthesised cosmological density}

Combining these effects and accounting for the coupling between cosmic expansion, deterministic binary dynamics, and the evolution of the host environment, the observed population 
density in the detector-frame is given by:
\begin{equation}
    \rho(\mathcal{T}_{obs}, e, t_{obs} | z) = \mathcal{C}(z) \frac{\mathcal{T}_{obs}^{8/3}}{g(e) 
    \gamma(e)^{3/8}} \int_{e}^{e_{max}} \eta_s \left( \mathcal{T}_{s,0}, e_0, t_{birth,s} \right) \gamma(e_0)^{3/8} 
    \mathcal{P}_{surv}(\mathcal{T}_{obs}, e, e_0, z) \, de_0~,
\label{eq:rhocosmo_final}
\end{equation}
where $\mathcal{T}_{s,0} = \mathcal{T}_{obs} [ \gamma(e_0)/\gamma(e) ]^{3/8} / (1+z)$ is the physical birth period at the source, 
and $t_{birth,s} = t_s(z) - \tau_s(e_0)$ { is the cosmic time of injection into the GW-driven transport domain. }
The redshift-dependent coupling constant $\mathcal{C}(z)$ is defined as:
\begin{equation}
    \mathcal{C}(z) = \frac{15}{152\pi} \frac{1}{(1+z)^2} \left[ \frac{1}{\Theta_s (1+z)} \right]^{5/3}~.
    \label{eq:Cprefactor}
\end{equation}
The term $\mathcal{P}_{surv}(\mathcal{T}_{obs}, e, e_0, z)$ is the \textit{cosmological survival probability}, which accounts for the dynamical depletion of the population across different cosmic epochs.
By substituting the PM dynamics and utilising the adiabatic invariant, we obtain an explicit form for the survival probability that depends only on the orbital 
parameters and the environmental depletion rate $\mu_s$:
\begin{equation}
\begin{split}
&    \mathcal{P}_{surv}(\mathcal{T}_{obs}, e, e_0, z) = \\ 
&    = \exp \left[ - \frac{15}{152\pi} {\Theta_s}^{-5/3} \frac{\mathcal{T}_{obs}^{8/3}}{(1+z)^{8/3} \gamma(e)} \int_{e}^{e_0} \frac{\mu_s(\mathcal{T}_s(x), x, t_s(z'(x))) \gamma(x)}{g(x)} dx \right]~.
\end{split}
\label{eq:psurv_explicit_cosmo}
\end{equation}

Remarkably, in Eq. \eqref{eq:psurv_explicit_cosmo}, the instantaneous redshift $z'$ is a function of the eccentricity $x$ along the characteristic path. For a binary observed at redshift $z$ with eccentricity $e$, the redshift $z'(x)$ at which it passed through eccentricity $x$ is implicitly defined by the cosmic time, {\it i.e.} the age of the universe, mapping:
\begin{equation}
    t_s(z'(x)) = t_s(z) - \Delta \tau_s(x, e)~,
\end{equation}
where 
\begin{equation}
\Delta \tau_s(x, e) = \frac{5}{128\pi} \, \Theta_s^{-5/3} \,{\displaystyle \frac{\mathcal{T}_s(x)^{8/3}}{\gamma(x)}} \left[ \Gamma(x^2) - \Gamma(e^2) \right],
\label{eq:taucosmo}
\end{equation} 
is the source-frame time-of-flight required to evolve from $x$ to $e$.

For a population with a redshift-dependent distribution of source-frame
component masses, the density derived above can be regarded as conditional
on the masses,
\[
\rho(\mathcal T_{\rm obs},e,t_{\rm obs}
\mid z,M_{1,s},M_{2,s}).
\]
The corresponding mass-marginalised population density at fixed redshift is
therefore
\[
\rho_{\rm pop}(\mathcal T_{\rm obs},e,t_{\rm obs}\mid z)
=
\int dM_{1,s}\,dM_{2,s}\,
p(M_{1,s},M_{2,s}\mid z)\,
\rho(\mathcal T_{\rm obs},e,t_{\rm obs}
\mid z,M_{1,s},M_{2,s}).
\]
{
In this mixture, $p(M_{1,s},M_{2,s}\mid z)$ is a prescribed
external mass weight, normalised over the adopted mass domain:
\[
\int dM_{1,s}\,dM_{2,s}\,
p(M_{1,s},M_{2,s}\mid z)=1.
\]
The mass-conditioned quantity $\rho$ is a number density per
unit external mass weight, rather than a probability density
normalised to unity in orbital phase space. Thus, the product
$p\,\rho$ is the joint number density per unit component masses.

The source $\eta_s$ entering each fixed-mass transport solution
uses the same convention: it may include mass-dependent
conditional injection amplitudes, but excludes the external
factor $p$. The product $p\,\eta_s$ therefore gives the joint
injection density per unit component masses. This specifies
how the source amplitude and the external mass weight enter
the population normalisation.
}
{
The external mass weight may formally be decomposed according
to progenitor metallicity $Z$:
\[
p(M_{1,s},M_{2,s}\mid z)
=
\int dZ\,
p(M_{1,s},M_{2,s}\mid Z,z)\,p(Z\mid z),
\]
where both conditional weights are normalised over their
respective variables. Here, $z$ labels the epoch at which the
population model is evaluated. The metallicity weight refers
to the progenitors associated with that reference mixture;
it is not automatically the metallicity distribution of
newly forming stars at the same redshift.

A prediction based on cosmic chemical evolution requires
the progenitor formation history and the delay between
progenitor formation and injection into the GW-driven domain.
These ingredients determine the joint injection history,
which must be factorised according to the source and mass-weight
convention specified above. The subsequent PM transit time
$\tau_s$ connects injection at
$t_{{\rm birth},s}=t_s(z)-\tau_s$ to observation at $t_s(z)$.
Thus, the source history is evaluated at the injection epoch,
while $\rho_{\rm pop}$ describes the population at the
observation epoch. The mixture relations alone do not supply
the formation history or the delay distribution.
}

The dependence on the cosmic time along the characteristic allows any
explicitly prescribed source or removal history in $\eta_s$ and $\mu_s$ to be
evaluated at the corresponding epoch. The dynamical evolution of the host
environment can therefore enter through externally specified source and
removal histories, while processes that redistribute binaries in orbital phase
space require additional environmental transport terms.

In Eq. \eqref{eq:rhocosmo_final}, the factor $(1+z)^{-2}$ corrects for the cosmological time dilation of 
the arrival rate and the concurrent stretching of the observed orbital period interval, while $\Theta_s(1+z)$ accounts for the redshifted masses that govern the apparent orbital decay, see Appendix \ref{app:cosmo_derivation}.

\section{A GC-inspired analytical benchmark}
{
Having established the general mathematical formalism, we now introduce a
controlled GC-inspired benchmark whose purpose is to illustrate the
time-dependent propagator in a setting simple enough to retain analytical
tractability. By focusing on a conditional phase-space density evaluated at
fixed component masses and adopting a separable source prescription, we isolate
the orbital transport generated by the Peters--Mathews flow. 
The benchmark provides an analytically controlled example of the
population-balance formalism, focusing specifically on the GW-driven transport
stage of the binary evolution.}

{
For this benchmark, we prescribe a phase-space source function
$\eta(\mathcal{T}_0,e_0,t)$ and assume complete separability between the
orbital variables and the temporal source history. We also set the survival
probability to unity, {\it i.e.} $\mathcal{P}_{\mathrm{surv}}=1$, so that
environmental removal processes are deliberately excluded from the illustrative
calculation. These assumptions are chosen to preserve analytical transparency
and to isolate the structure of the time-dependent Peters--Mathews propagator.}

{
In the following, the term ``birth'' denotes entry into the prescribed source
population of the transport problem. The preceding astrophysical evolution of
the compact binary, including stellar evolution and environmental processing,
is absorbed into the specification of the source population and lies outside
the GW-driven propagation stage considered in the benchmark.
}
Let us start by discussing the birth-rate model.
The number of binaries forming per unit time and phase-space volume is given by the product of the total number of systems $N_{\rm tot}$, 
the orbital distributions $\psi$ and $\phi$, and the formation history $\mathcal{G}(t)$:
\begin{equation}
    \eta(\mathcal{T}_0, e_0, t) = N_{\rm tot} \, \psi(\mathcal{T}_0) \, \phi(e_0) \, \mathcal{G}(t)~.
    \label{eq:modelGC}
\end{equation}

The model assumes that the random variables of the initial periods and initial eccentricity are independent.  In reality, these two variables are interrelated, as shown in the literature.
However, to our knowledge, there exists no closed-form analytical model in the literature providing a non-separable joint birth distribution $\eta(\mathcal{T}_0, e_0, t)$
 for compact binaries formed in dense stellar environments, even in the simplified case of fixed component masses. 
 Correlations between orbital period and eccentricity are known to emerge in numerical scattering experiments and Monte Carlo cluster simulations, 
 but these correlations are empirical and model-dependent, and do not admit a general analytical representation.
 

{For the controlled benchmark considered here, we adopt a Log-Flat source-period
distribution ($\propto 1/\mathcal{T}_0$) over a finite prescribed interval
$[\mathcal{T}_{\min},\mathcal{T}_{\max}]$. The two limits should therefore be
understood as support parameters of the illustrative source model rather than
as universal physical boundaries of globular-cluster binaries. Their numerical
values used in the benchmark are specified below.}

The normalised distribution is:
\begin{equation}
    \psi(\mathcal{T}_0) = [\ln(\mathcal{T}_{\max}/\mathcal{T}_{\min})]^{-1} \, \frac{1}{\mathcal{T}_0} \quad \text{for } \mathcal{T}_{\min} \le \mathcal{T}_0 \le \mathcal{T}_{\max}~,
    \label{eq:logflat_period}
\end{equation}
and zero otherwise, where  $[\ln(\mathcal{T}_{\max}/\mathcal{T}_{\min})]^{-1}$ is a normalisation constant.

 Under the assumption of  a thermalised population due to dynamical interactions \cite{Zevin2021}, we adopt the following eccentricity distribution:
\begin{equation}
    \phi(e_0) = 2e_0 \quad \text{for } 0 \le e_0 < 1~.
\end{equation}

The formation rate is modelled as a delayed exponential decay. 
We utilise the Heaviside step function $H(\cdot)$ to enforce the start time:
\begin{equation}
    \mathcal{G}(t) = H(t - t_{\rm start}) \, \frac{1}{\tau_{\rm dep}} \exp\left(-\frac{t - t_{\rm start}}{\tau_{\rm dep}}\right)~.
\end{equation}

{
For the illustrative benchmark considered below, we adopt
$t_{\rm start}=0.2$ Gyr and $\tau_{\rm dep}=2$ Gyr.
}
Since we are only interested in the present-day population, the formation history is integrated up to the current cosmic time. 
The exponential model ensures that late-time formation contributes negligibly.

The pre-factor $N_{\text{tot}}$ sets the absolute scale of the population based on the cluster properties. 
However, since the specific values of these astrophysical parameters act only as a global multiplier, in the following analysis we will factor them out by adopting the normalised density $\hat{\rho} = \rho / N_{\text{tot}}$.
\subsection{Explicit derivation of the density equation}

We start from the general analytical solution for the time-dependent population density (\ref{eq:final_rho_explicit}).

The key feature of the Log-Flat model is the algebraic cancellation between the source term and the Jacobian of the PM flow. 
By substituting the specific source term $\eta$ into the integrand of Eq. (\ref{eq:final_rho_explicit}), we obtain:

\begin{equation}
    \eta(\mathcal{T}_0, x, t-\tau) [\gamma(x)]^{3/8} = \frac{N_{\rm tot}}{ \ln(\mathcal{T}_{\max}/\mathcal{T}_{\min})}
    \left( \frac{1}{\mathcal{T}_0(x)} \right) 2x \, \mathcal{G}(t - \tau) \, [\gamma(x)]^{3/8}~.
\end{equation}

Using the adiabatic invariant (\ref{eq:eqC}), we can express the inverse birth period as:
\begin{equation}
    \frac{1}{\mathcal{T}_0(x)} = \frac{1}{\mathcal{T}} \left[ \frac{\gamma(e)}{\gamma(x)} \right]^{3/8}~.
\end{equation}

Substituting this back into the integrand expression, the terms involving $\gamma(x)$ cancel exactly:
\begin{equation}
    \frac{1}{\mathcal{T}_0(x)} [\gamma(x)]^{3/8} = \frac{1}{\mathcal{T}} \left[ \frac{\gamma(e)}{\gamma(x)} \right]^{3/8} [\gamma(x)]^{3/8} = \frac{[\gamma(e)]^{3/8}}{\mathcal{T}}.
\label{eq:simpli}
\end{equation}

Consequently, the integrand simplifies significantly, isolating the time-dependent and eccentricity-dependent components.
\noindent Combining the results, Eq. (\ref{eq:simpli}), with the model, Eq.  (\ref{eq:modelGC}), the final population density for the GC model is:
\begin{equation}
    \rho(\mathcal{T}, e, t) = A \, \mathcal{T}^{5/3} \, \frac{h(e)}{[\gamma(e)]^{5/8}} \, \mathcal{I}(e, t)~.
\end{equation}

The global normalisation constant $A$ combines the GR scaling with the total
number of systems $N_{\rm tot}$ formed over the cluster history. It is defined as:
\begin{equation} \label{eq:Full_A}
    A = \frac{15}{152\pi}\,
    \Theta^{-5/3}
    \frac{N_{\rm tot}}
    {\ln(\mathcal{T}_{\max}/\mathcal{T}_{\min})}~.
\end{equation}

In the following numerical analysis, we will present the results in terms of the \textit{normalised density} $\hat{\rho} = \rho / N_{\rm tot}$. 
This choice isolates the universal features of the phase-space transport from the specific, and often model-dependent \cite{Weatherford2020,Rodriguez2016},
total number of systems formed in a particular environment.
The remaining integral aggregates the contributions from all past formation epochs, weighted by the eccentricity distribution. 
\begingroup

For consistency with the finite support of the prescribed source-period
distribution, the reconstructed source period $\mathcal{T}_0$ must satisfy
\[
\mathcal{T}_{\min}
\leq
\mathcal{T}_0
\leq
\mathcal{T}_{\max}.
\]
Using the adiabatic-invariant relation
\[
\mathcal{T}_0(x)
=
\mathcal{T}
\left[
\frac{\gamma(x)}{\gamma(e)}
\right]^{3/8},
\]
the integral can equivalently be written as
\begin{equation}
    \mathcal{I}(e,t)
    =
    \int_{e}^{1}
    2x\,\mathcal{G}\!\left(t-\tau(x,e)\right)
    H\!\left[
        \mathcal{T}_{\max}
        -
        \mathcal{T}
        \left(\frac{\gamma(x)}{\gamma(e)}\right)^{3/8}
    \right]
    H\!\left[
        \mathcal{T}
        \left(\frac{\gamma(x)}{\gamma(e)}\right)^{3/8}
        -
        \mathcal{T}_{\min}
    \right]
    dx .
    \label{eq:integral_expanded}
\end{equation}

The two Heaviside factors in Eq.~\eqref{eq:integral_expanded} impose, respectively, the upper and lower
boundaries of the prescribed source-period support. Since $\gamma(x)$ is
monotonically increasing for $0<x<1$, these constraints can be implemented
equivalently through explicit integration boundaries.

The lower boundary is
\begin{equation}
x_{\rm low}
=
\begin{cases}
e,
&
\mathcal{T}\geq\mathcal{T}_{\min},
\\[1.2ex]
\gamma^{-1}\!\left[
\gamma(e)
\left(
\displaystyle\frac{\mathcal{T}_{\min}}{\mathcal{T}}
\right)^{8/3}
\right],
&
\mathcal{T}<\mathcal{T}_{\min}.
\end{cases}
\label{eq:xlow}
\end{equation}
In particular, when the current period is smaller than the minimum source
period, $\mathcal{T}<\mathcal{T}_{\min}$, the lower boundary satisfies
$x_{\rm low}>e$. Such systems are not excluded from the population: they may
have entered the source distribution with
$\mathcal{T}_0\geq\mathcal{T}_{\min}$ and subsequently evolved to periods
below $\mathcal{T}_{\min}$ through GW-driven orbital decay.

The upper source-period boundary is determined by
\begin{equation}
\gamma(x_{\rm high})
=
\gamma(e)
\left(
\frac{\mathcal{T}_{\max}}{\mathcal{T}}
\right)^{8/3}.
\label{eq:xhigh}
\end{equation}
Combining the source-period support with the causal horizon $e_{\max}$, the
effective upper integration boundary is
\begin{equation}
x_{\rm up}
=
\min\!\left(x_{\rm high},e_{\max}\right).
\label{eq:xup}
\end{equation}
Therefore, Eq.~\eqref{eq:integral_expanded} may be evaluated equivalently as
\begin{equation}
\mathcal{I}(e,t)
=
\int_{x_{\rm low}}^{x_{\rm up}}
2x\,\mathcal{G}\!\left(t-\tau(x,e)\right)\,dx,
\label{eq:integral_bounded}
\end{equation}
provided that $x_{\rm low}<x_{\rm up}$; otherwise the contribution is zero.

\endgroup

\subsection{Benchmark support of the source-period distribution}
\label{sec:seipdue}

\begingroup

The illustrative Log-Flat source-period distribution is defined over the
finite interval
$[\mathcal{T}_{\min},\mathcal{T}_{\max}]$.
For the benchmark considered here, we adopt
\begin{equation}
    \mathcal{T}_{\min}=1~{\rm day},
    \qquad
    \mathcal{T}_{\max}=10^{5}~{\rm days}.
    \label{eq:benchmark_period_support}
\end{equation}

These parameters specify the support of the source distribution and provide a
broad period interval over which the time-dependent Peters--Mathews transport
can be illustrated. In a realistic globular-cluster population, the effective
injection range into the GW-driven transport regime would depend on the binary
formation channel, the cluster properties, and the preceding dynamical
evolution, and could be supplied by stellar-dynamical or population-synthesis
calculations.

The corresponding Log-Flat normalisation is determined by
$\ln(\mathcal{T}_{\max}/\mathcal{T}_{\min})$, while the same support parameters
enter the lower and upper integration boundaries derived in the preceding
section.

\endgroup

\section{Numerical results and discussion}
\label{sec:numerical_results}

Turning to the phenomenological implications, we present some numerical results obtained by applying our time-dependent framework to the benchmark 
GC model described in the previous section. We systematically explore the phase-space dynamics through two-dimensional topographical maps.
We then extract one--dimensional density slices to illustrate the gravitational--wave--driven stacking effect and the associated peak migration. 
Finally, we analyse the instantaneous crossing statistics at the LISA,
ground-based, and ISCO thresholds, including their eccentricity-binned
fractions.

We apply the non-stationary Lagrangian framework to a benchmark population of equal-mass binary BHs with $M_1 = M_2 = 40 \, M_\odot$.
Recent analyses of the LISA detectability horizon~\cite{buscicchio2025} confirm that this mass range represents the sweet spot for multiband observations, 
identifying the sub-population of stellar-mass binaries resolvable by LISA that will subsequently merge within the sensitivity band of ground-based interferometers.
As anticipated in pioneering studies on cluster dynamics \cite{Benacquista2001}, and verified within the Mock LISA Data Challenges \cite{Babak_2010},
these environments are prime factories for sources that are crucial for multiband astronomy. In this context, it is worthwhile to mention the possible window of continuity at the other extreme of the bandwidth between pulsar arrays and space interferometers \cite{Spallicci-2013}.  

{
The benchmark population is evaluated at an age of $t=13$ Gyr. Its prescribed
source history is represented by a delayed exponential beginning at
$t_{\rm start}=0.2$ Gyr, with characteristic time-scale
$\tau_{\rm dep}=2$ Gyr.
} The orbital source term assumes a Log-Flat period distribution and a thermal eccentricity distribution $\phi(e_0) = 2e_0$. For isolating the universal dynamics of the model, all results are presented in terms of the normalised density $\hat{\rho} = \rho/N_{tot}$ and the normalised merger rate $\hat{\mathcal{R}} = \mathcal{R}/N_{tot}$.

\subsection{Phase-Space topography and the causal horizon}

\begin{figure}[htbp]
    \centering
    \includegraphics[width=0.8\textwidth]{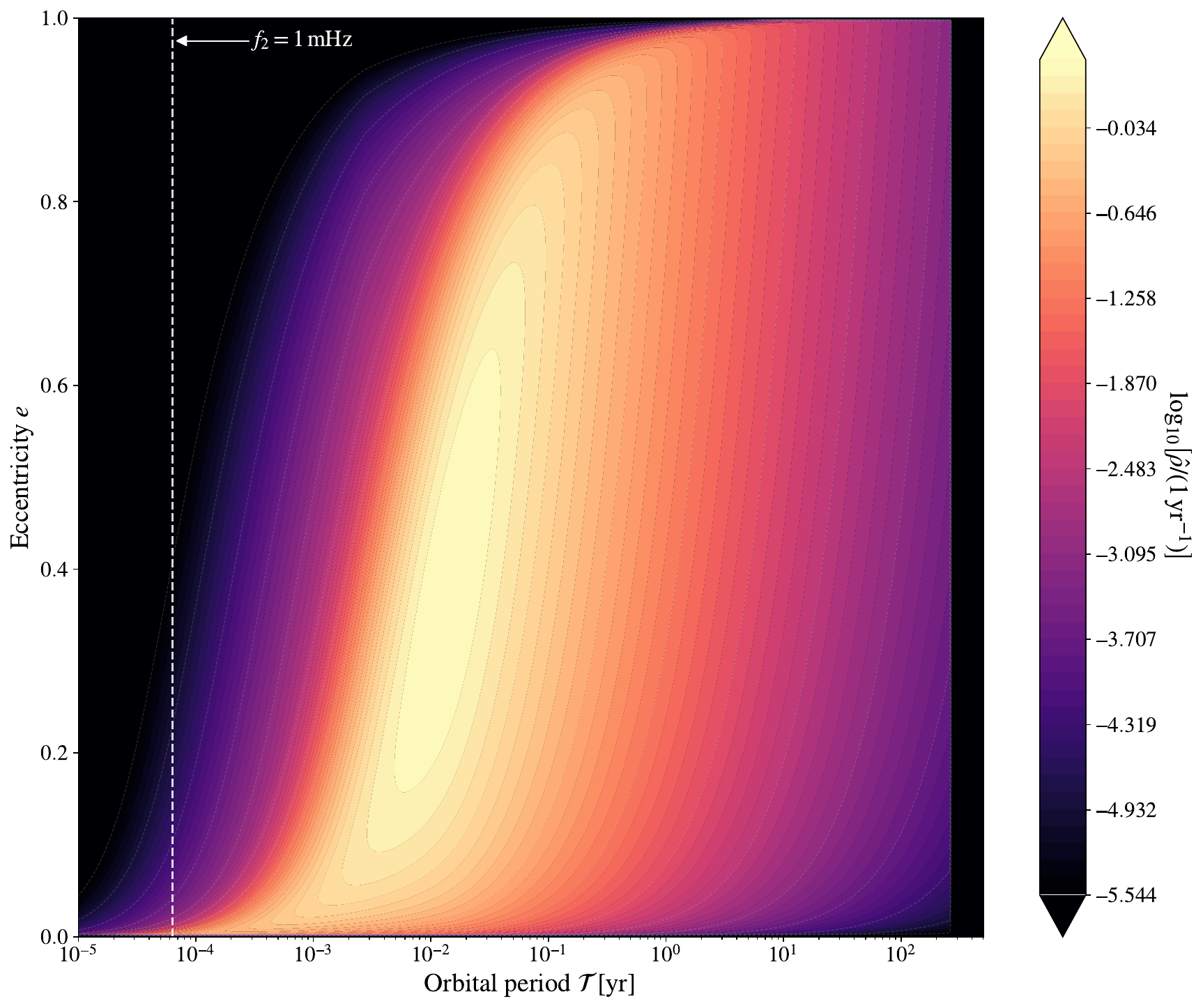}
    \caption{Topographical map of the present-day  normalised phase-space density
	$\log_{10}\!\left[\hat{\rho}(\mathcal{T},e)/(1\,{\rm yr}^{-1})\right]$ in the period--eccentricity plane for the benchmark
	GC model.
	The density is normalised to the total number of systems formed over the cluster
	history, $\hat{\rho}=\rho/N_{\mathrm{tot}}$.
	The distribution follows the deterministic PM trajectories, with a
	pronounced accumulation ({\it stacking}) toward shorter periods due to the 
	gravitational-wave--driven orbital contraction.
	{The vertical dashed line marks the reference-period surface defined by the second orbital harmonic $f_2=2/\mathcal T=1\,\mathrm{mHz}$.}
The finite population age and the upper support boundary of the prescribed
source-period distribution jointly delimit the high-eccentricity region of the
phase-space density.}
    \label{fig:topography}
\end{figure}

The global structure of the population is captured by the two-dimensional topographical map of the normalised density in the period--eccentricity plane, Fig. ~\ref{fig:topography}.

The population traces a characteristic locus following the deterministic PM trajectories. 
{At high periods ($\mathcal{T}>1$ yr), the distribution retains a stronger
imprint of the prescribed birth distribution.}
As systems evolve toward { shorter orbital periods},
the density concentrates due to orbital contraction. A critical feature is the \textit{causal horizon} on the right 
edge ($e \to 1$): the density drops smoothly because the hereditary integral combines contributions from binaries born continuously 
over a Gyr-timescale formation epoch; the superposition of their individual, time-shifted horizons produces a blended, gradual decay.

\subsection{Stacking effect and peak migration}

\begin{figure}[htbp]
    \centering
    \includegraphics[width=0.8\textwidth]{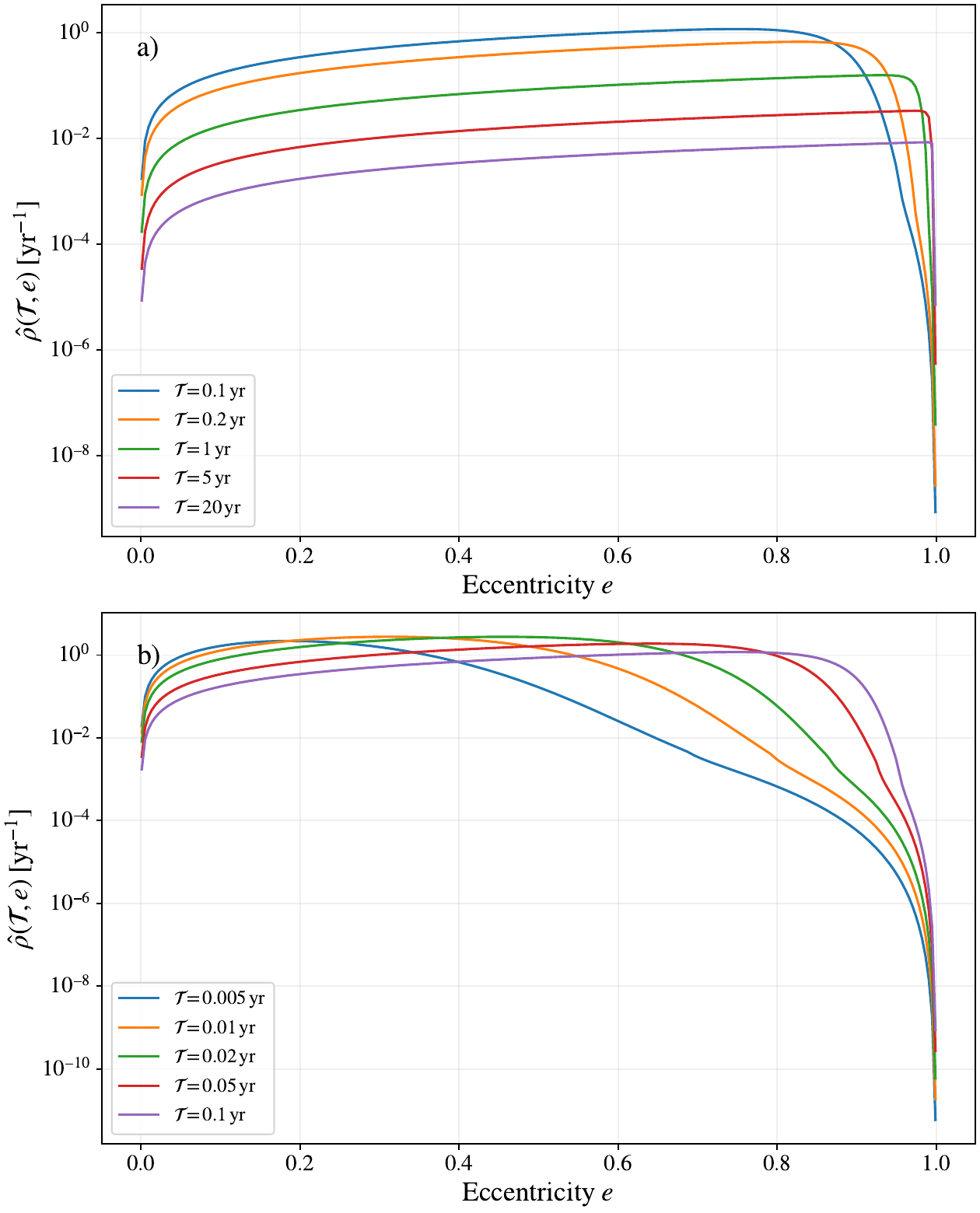}
    \caption{
Normalised population density $\hat{\rho}(\mathcal{T}, e)$ as a function of eccentricity for
different orbital period ranges, illustrating the gravitational--wave--driven
stacking and circularisation of the population.
(\textit{a}) Long-period regimes, $\mathcal{T}\in[0.1,\,20]\,\mathrm{yr}$.
(\textit{b}) Short-period,  weak-field inspiral regimes,
$\mathcal{T}\in[0.005,\,0.1]\,\mathrm{yr}$, preceding the strong-field late inspiral.
The density profiles exhibit a characteristic
{\it stacking effect}, with enhanced local density
peaks in some shorter-period regimes.
Simultaneously, the peak of the distribution migrates toward lower
eccentricities, providing a direct manifestation of the gravitational--wave--driven
orbital circularisation.
}
\label{fig:slices}
\end{figure}

The evolution of the population across different orbital-period regimes is
illustrated by the one-dimensional slices of the density at fixed orbital
periods shown in Fig.~\ref{fig:slices}.

Figure~\ref{fig:slices} illustrates the \textit{stacking effect}: some shorter-period profiles attain higher local peak densities 
(compare the $10^{-1}$ scales in Fig.~\ref{fig:slices}a to the $10^{0}$ scales in Fig.~\ref{fig:slices}b). 
Although the acceleration of the inspiral
($\dot{\mathcal{T}} \propto \mathcal{T}^{-5/3}$)
tends to dilute the population, the combined effects
of eccentricity focusing and the prescribed source
history can nevertheless produce local accumulation
(\textit{stacking}) in the density profiles.
This redistribution can enhance the local peak
density in certain orbital-period ranges.
Furthermore, we observe \textit{peak migration}: at large periods, {\it e.g.} $20$ yr, the population
is most dense at $e \approx 0.99$, whereas at $\mathcal{T} = 0.005$ yr, the peak has migrated
to $e \approx 0.19$, illustrating the shift of the population density toward lower eccentricities.

\subsection{Multiband crossing  statistics and eccentricity binning}

{
Finally, we analyse the normalised flux of systems crossing two
reference-period surfaces, defined by the second orbital harmonic
$f_2=2/\mathcal T$ at $1\,\mathrm{mHz}$ and $10\,\mathrm{Hz}$,
and the adopted ISCO boundary. For eccentric binaries, the second
harmonic need not be the dominant GW harmonic; these reference
surfaces therefore do not by themselves define entry into a
detector's sensitive band.
}
\begin{figure}[htbp]
    \centering
    \includegraphics[width=0.8\textwidth]{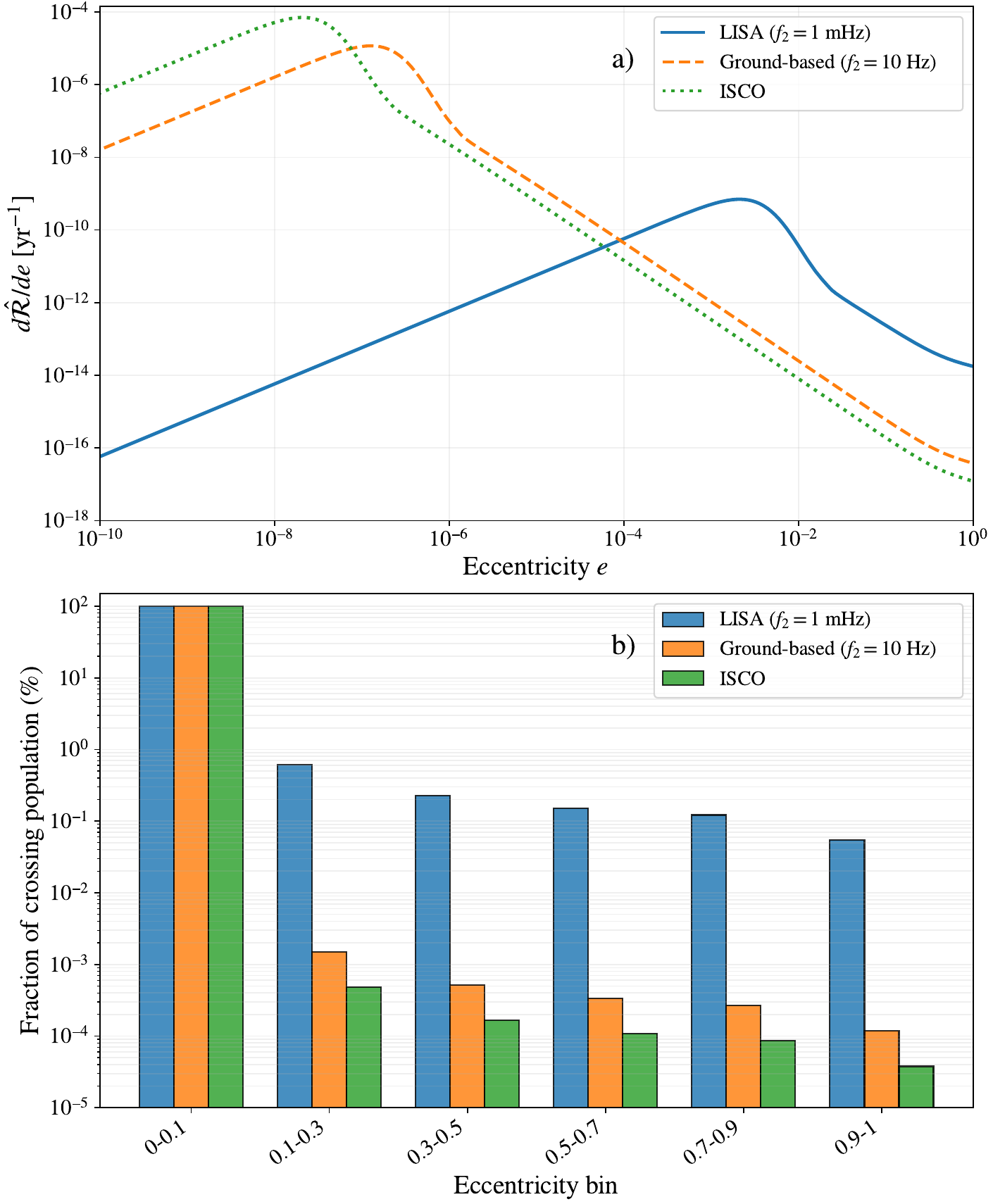}
\caption{
{
{
Instantaneous eccentricity statistics of $40+40\,M_\odot$
binary BHs crossing three reference surfaces at a population
age $t=13$ Gyr.
(\textit{a}) Normalised differential crossing flux
$\mathrm{d}\hat{\mathcal R}/\mathrm{d}e$ at the constant-period
surfaces defined by $f_2=2/\mathcal T=1\,\mathrm{mHz}$ and
$10\,\mathrm{Hz}$, and at the adopted ISCO boundary.
}
The three curves use the same global population normalisation and are not
individually normalised to unit area. The logarithmic eccentricity axis
resolves the strongly concentrated low-eccentricity distributions at the
ground-based and ISCO thresholds.
(\textit{b}) Eccentricity-binned fractions for the same three crossing
surfaces. For each threshold, the bin fractions are normalised to the total
crossing flux through that surface. The three distributions therefore
represent distinct instantaneous crossing populations evaluated at the same
population age, rather than the successive evolution of a single binary
cohort.
}
}
    \label{fig:merger_stats}
\end{figure}

{
Figure~\ref{fig:merger_stats}a displays the instantaneous differential
crossing flux $d\hat{\mathcal{R}}/de$ at the three characteristic
orbital-period thresholds. The three curves share the same global population
normalisation and are therefore directly comparable in amplitude; they are not
individually normalised to unit area. The characteristic eccentricities
decrease markedly as the threshold period decreases. The LISA crossing
population peaks at $e\simeq2.2\times10^{-3}$, whereas the ground-based and
ISCO crossing populations peak at approximately $1.3\times10^{-7}$ and
$2.1\times10^{-8}$, respectively. The logarithmic eccentricity axis resolves
the strongly concentrated low-eccentricity distributions at the ground-based
and ISCO thresholds.
}

{
The three curves represent distinct instantaneous populations crossing
different constant-period surfaces at the same population age,
$t=13$ Gyr. Because the prescribed source history is time dependent, each
crossing population samples its own distribution of formation times.
Accordingly, the three curves provide the eccentricity statistics associated
with the LISA, ground-based, and ISCO crossing surfaces at the same population
age.
}

{
Figure~\ref{fig:merger_stats}b shows the corresponding eccentricity-binned
fractions, normalised separately to the total instantaneous crossing flux
through each threshold. The fraction with $e<0.1$ is $98.8338\%$ at the LISA
threshold, $99.99728\%$ at the $10$ Hz threshold, and $99.99913\%$ at the
ISCO, showing the strong concentration of the ground-based and ISCO crossing
populations at very small eccentricities.}

{
The ISCO crossing fractions are obtained by propagating the orbit-averaged
Peters--Mathews flow up to the adopted absorbing boundary. Higher-order
post-Newtonian corrections modify both the period and eccentricity drift and
therefore the time of flight, phase-space Jacobian, and crossing flux. These
corrections are especially relevant to the extreme-eccentricity tail, where
the orbit-averaged approximation becomes least accurate. Consequently, the
very small residual eccentric fraction at the ISCO should be regarded as a
Peters--Mathews benchmark value rather than a precision strong-field
prediction. Replacing the Peters--Mathews drift by a higher-order inspiral
model preserves the population-transport equation, although the corresponding
characteristic flow will in general no longer retain the same closed-form
representation.
}

{
At the LISA crossing surface, a small but finite eccentric tail remains above
$e=0.1$. Table~\ref{tab:lisa_eccentricity_fractions} resolves this residual
population into eccentricity bins and reports both the differential bin
fractions and the corresponding cumulative fractions. The tail decreases
progressively toward larger eccentricities but remains populated up to the
highest eccentricity interval considered.
}

\begin{table}[h!]
\centering
\caption{
{
Eccentricity fractions of the model population crossing the
reference-period surface defined by
$f_2=2/\mathcal T=1\,\mathrm{mHz}$ at $t=13\,\mathrm{Gyr}$.
The second column gives the fraction in each eccentricity bin,
while the third column gives the cumulative fraction above the
lower edge of the corresponding bin. Percentages are normalised
to the total instantaneous crossing flux through this surface.
}
}
\begin{tabular}{ccc}
\hline\hline
Eccentricity range
& Bin fraction [\%]
& Cumulative fraction [\%] \\
\hline
$0 \le e < 0.1$
& $98.8338$
& $100.0000$ \\

$0.1 \le e < 0.3$
& $0.6137$
& $1.1662$ \\

$0.3 \le e < 0.5$
& $0.2251$
& $0.5525$ \\

$0.5 \le e < 0.7$
& $0.1512$
& $0.3274$ \\

$0.7 \le e < 0.9$
& $0.1219$
& $0.1762$ \\

$0.9 \le e < 1$
& $0.0543$
& $0.0543$ \\
\hline\hline
\end{tabular}
\label{tab:lisa_eccentricity_fractions}
\end{table}

{
The numerical implementation, convergence tests, and independent
checks of the crossing statistics are reported in
Appendix~\ref{app:numerical_checks}.
}
\section{Conclusion}

In this work, we have developed a non-stationary analytical framework for the
statistical evolution of compact binary populations undergoing
gravitational-wave-driven orbital evolution. By solving the non-homogeneous
continuity equation via the method of characteristics and exploiting the
closed-form Peters--Mathews dynamics, we have derived an explicit
time-dependent propagator in the two-dimensional
$(\mathcal{T},e)$ phase space. The population density is expressed as a
causal hereditary integral of the source history, weighted by the associated
two-dimensional Jacobian and, when present, by the survival probability. The
classical stationary population statistics are recovered as the long-time
limit of the same formulation.

The modular structure of the framework allows prescribed source and genuine
removal processes to be incorporated through $\eta$ and $\mu$, respectively,
while retaining the analytical Peters--Mathews transport solution. Processes
that continuously modify the orbital elements of surviving binaries, such as
repeated stellar encounters or environmental hardening, require additional
transport terms. These may be represented by drift or diffusion contributions,
or more generally by a non-local gain--loss scattering operator acting in
orbital phase space. Transition kernels obtained from dedicated scattering
calculations, cluster-dynamical simulations, or population-synthesis models
could therefore provide external inputs to an extended population-balance
description.

The controlled globular-cluster-inspired benchmark illustrates several
features of the time-dependent transport. The phase-space density develops the
stacking structure associated with the deterministic PM flow, while the
accessible high-eccentricity region is jointly constrained by the finite
population age and by the prescribed support of the source distribution.
The instantaneous populations crossing the LISA, ground-based, and ISCO
thresholds are concentrated at progressively smaller characteristic
eccentricities. The ground-based and ISCO crossing distributions are strongly
concentrated at very small eccentricities, whereas the LISA crossing
population retains a small but finite higher-eccentricity tail, quantified by
the binned and cumulative fractions reported in
Table~\ref{tab:lisa_eccentricity_fractions}.

The analytical propagator provides a deterministic evaluation of the
GW-driven transport once the source history, removal history, and population
parameters are specified. It can therefore be used as a building block for
more complete population models in which the astrophysical source
distribution is supplied externally, for example by stellar-evolution,
population-synthesis, or cluster-dynamical calculations.
{
For applications within realistic cluster simulations, an important
next step is to optimise the repeated evaluation and inversion of
the characteristic relations describing the GW-driven evolution
of dynamically decoupled binaries. This can build on the techniques
developed in Refs.~\cite{Pierro1996NuovoCimento,Pierro2002},
extended through local expansions near the singular endpoint.
Their implementation and validation within such simulations
would provide a natural continuation of the present benchmark.
}

A further extension is the replacement of the leading-order
Peters--Mathews drift by higher-order post-Newtonian dynamics. The explicit
transport formulation provides a controlled route for assessing, order by
order, how successive relativistic corrections modify the characteristic
flow, the time of flight, the phase-space Jacobian, and the resulting crossing
statistics, particularly in the high-eccentricity and strong-field regimes.

The numerical application considered here is restricted to a single
equal-mass binary-black-hole benchmark with a prescribed source history and
source-period support. A quantitative comparison with observed merger rates
or catalogue-level population constraints additionally requires realistic
distributions of masses, spins, metallicities, and host environments,
together with cosmological volume weighting and detector selection effects
\cite{Mandel2010, Bavera2023, Cokelaer_2009, Croce_2012}. 
Incorporating these ingredients provides a
natural extension of the time-dependent transport framework developed here.

\section*{Acknowledgments}
The authors would like to warmly thank Prof. Innocenzo M. Pinto for insightful discussions and valuable comments during the development of this work. 

\appendix

\section{Rigorous derivation of the time-dependent population density}
\label{app:A}

In this appendix, we provide a self-consistent derivation of the non-stationary population density $\rho(\mathcal{T}, e, t)$ by applying the method of characteristics to the inhomogeneous continuity equation. This derivation links the deterministic PM orbital evolution to a time-varying birth-rate $\eta$ and a depletion (sink) term $\mu$.

\subsection{The governing PDE}

Let $\mathbf{x} = (\mathcal{T}, e)$ be a point in the  period--eccentricity phase space. 
The evolution of the density $\rho(\mathbf{x}, t)$ is governed by the continuity equation in the presence of a source term $\eta(\mathbf{x}, t)$ and a removal rate $\mu(\mathbf{x}, t)$:
\begin{equation}
\frac{\partial \rho(\mathbf{x}, t)}{\partial t} + \nabla \cdot [\rho(\mathbf{x}, t) \mathbf{v}(\mathbf{x})] = \eta(\mathbf{x}, t) - \mu(\mathbf{x}, t) \rho(\mathbf{x}, t)~,
\label{eq:app_continuity}
\end{equation}
where $\mathbf{v}(\mathbf{x}) = (\dot{\mathcal{T}}, \dot{e})$ is the velocity field defined by the PM equations. By expanding the divergence operator, Eq. \eqref{eq:app_continuity} can be recast as a first-order linear transport equation:
\begin{equation}
\frac{\partial \rho}{\partial t} + \mathbf{v} \cdot \nabla \rho = \eta(\mathbf{x}, t) - \rho \left( \nabla \cdot \mathbf{v} + \mu(\mathbf{x}, t) \right)~.
\label{eq:app_transport}
\end{equation}

In this representation, the term $-\rho (\nabla \cdot \mathbf{v} + \mu)$ accounts for the local density change associated with the
divergence of the deterministic flow and for the physical depletion of the population.

\subsection{The Euler-Jacobi theorem and the Jacobian flow}

Following the theory of linear first-order PDEs, we define the characteristic curves $\mathbf{X}(t')$ as the solutions to the autonomous dynamical system:
\begin{equation}
\frac{d\mathbf{X}}{dt'} = \mathbf{v}(\mathbf{X}), \quad \text{with } \mathbf{X}(t) = \mathbf{x}~.
\end{equation}

The total derivative of the density along a characteristic is $d\rho/dt' = \partial \rho/\partial t + \mathbf{v} \cdot \nabla \rho$. Substituting this into Eq. \eqref{eq:app_transport}, we obtain an Ordinary Differential Equation (ODE) along the flow:
\begin{equation}
\frac{d}{dt'} \rho(\mathbf{X}(t'), t') + \left[ \nabla \cdot \mathbf{v} + \mu(\mathbf{X}(t'), t') \right] \rho(\mathbf{X}(t'), t') = \eta(\mathbf{X}(t'), t')~.
\label{eq:app_ode_char}
\end{equation}

For solving Eq. \eqref{eq:app_ode_char}, we recall the Euler-Jacobi theorem (Liouville's formula) \cite{ArnoldMechanics}, which relates the divergence of the velocity field to the Jacobian determinant of the flow, $J(t', t_0) = \det (\partial \mathbf{X}(t') / \partial \mathbf{x}_0)$:
\begin{equation}
\frac{d}{dt'} J(t', t_0) = [\nabla \cdot \mathbf{v}]_{\mathbf{X}(t')} J(t', t_0), \quad J(t_0, t_0) = 1~.
\end{equation}

\subsection{Formal Lagrangian solution with depletion}

{
Integrating Eq.~\eqref{eq:app_ode_char} from the onset of the
prescribed injection history $t_{start}$ to the observation
time $t$, and assuming a \textit{null initial population}
$\rho(\mathbf{x},t_{start})=0$, the general solution is:}
\begin{equation}
\rho(\mathbf{x}, t) = \int_{t_{start}}^{t} \eta(\mathbf{X}(t'), t') \exp \left( -\int_{t'}^{t} \left[ \nabla \cdot \mathbf{v} + \mu(\mathbf{X}(s), s) \right] ds \right) dt'~.
\end{equation}

Using the Jacobian property $\exp( -\int_{t'}^{t} \nabla \cdot \mathbf{v} \, ds ) = J(t', t_{start}) / J(t, t_{start})$, and transforming the integration variable to the look-back time $\tau = t - t'$, the solution becomes:
\begin{equation}
\rho(\mathbf{x}, t) = \int_{0}^{t-t_{start}} \eta(\mathbf{X}(t-\tau), t-\tau) \frac{J(t-\tau, t_{start})}{J(t, t_{start})} \mathcal{P}_{surv}(\tau; \mathbf{x}, t) \, d\tau~,
\end{equation}
where we have introduced the \textit{survival probability} $\mathcal{P}_{surv}$:
\begin{equation}
\mathcal{P}_{surv}(\tau; \mathbf{x}, t) = \exp \left( -\int_{0}^{\tau} \mu(\mathbf{X}(t-s), t-s) ds \right)~.
\end{equation}

To map this solution onto the physical variables, we identify the backward-evolved state $\mathbf{X}(t - \tau) \equiv (\mathcal{T}_0, e_0)$ as the birth state. Utilising the composition property of the Jacobian, $J(t-\tau, t_{start}) / J(t, t_{start}) = J(t-\tau, t)$, we obtain the final hereditary integral:
\begin{equation}
\rho(\mathbf{x}, t) = \int_{0}^{t-t_{start}} \eta(\mathcal{T}_0, e_0, t-\tau) \left| \det \frac{\partial(\mathcal{T}_0, e_0)}{\partial(\mathcal{T}, e)} \right| \mathcal{P}_{surv}(\tau; \mathcal{T}, e) \, d\tau~.
\label{eq:app_rho_final}
\end{equation}

This result proves that the observed population density is the hereditary integral of the formation history, weighted by the exact 2D Jacobian of the PM flow and attenuated by the cumulative risk of dynamical depletion along the orbital trajectory.

\subsection{Explicit derivation in birth eccentricity}

For recovering the final explicit form, we transform the integration variable from look-back time $\tau$ to birth eccentricity $e_0$. Using the relation $d\tau = de_0 / |\dot{e}(\mathcal{T}_0, e_0)|$ and the 2D Jacobian result derived in Eq.~\eqref{eq:iacobiano}:
\begin{equation}
\left| \det \frac{\partial(\mathcal{T}_0, e_0)}{\partial(\mathcal{T}, e)} \right| = \frac{\mathcal{T}_0}{\mathcal{T}} \frac{|\dot{e}(\mathcal{T}_0, e_0)|}{|\dot{e}(\mathcal{T}, e)|}~,
\end{equation}
the density integral \eqref{eq:app_rho_final} can be rewritten as:
\begin{equation}
\rho(\mathcal{T}, e, t) = \frac{1}{\mathcal{T} |\dot{e}(\mathcal{T}, e)|} \int_{e}^{e_{max}} \eta(\mathcal{T}_0, e_0, t-\tau) \mathcal{T}_0
\mathcal{P}_{surv}(\mathcal{T}, e, e_0) \, de_0~.
\end{equation}
Note that $\dot{\,}$ indicates the derivative with respect to time.

Substituting the adiabatic invariant $\mathcal{T}_0 = \mathcal{T} [\gamma(e_0)/\gamma(e)]^{3/8}$ and the physical expression for the eccentricity drift $|\dot{e}|$, and utilising the auxiliary function identity $h(e)/\gamma(e) = [g(e)\gamma(e)^{3/8}]^{-1}$, we obtain the generalised density equation:
\begin{equation}
\rho(\mathcal{T}, e, t) = \frac{15}{152\pi} {\Theta}^{-5/3} \mathcal{T}^{8/3} \frac{h(e)}{\gamma(e)} \int_{e}^{e_{max}} \eta(\mathcal{T}_0, e_0, t-\tau) \gamma(e_0)^{3/8} \mathcal{P}_{surv}(\mathcal{T}, e, e_0) \, de_0~,
\end{equation}
where the survival probability along the orbital trajectory is:
\begin{equation}
\mathcal{P}_{surv}(\mathcal{T}, e, e_0) = \exp \left( - \int_{e}^{e_0} \frac{\mu(\mathcal{T}(x), x, t-\Delta\tau(x;e))}{|\dot{e}(\mathcal{T}(x), x)|} dx \right).
\label{eq:survprob}
\end{equation}~

Here the argument $t-\Delta\tau(x;e)$ represents the physical time at which the system crosses
eccentricity $x$ along the characteristic connecting $(\mathcal{T}_0,e_0)$ to $(\mathcal{T},e)$, {\it {\it i.e.}} is given  by the equation:
\begin{equation}
\Delta\tau(x;e)
=
\frac{5}{128\pi} \, \Theta^{-5/3} \,
\frac{\mathcal{T}^{8/3}}{\gamma(e)}
\left[\Gamma(x^2)-\Gamma(e^2)\right]~.
\end{equation}

This derivation proves that the inclusion of a phase-space and time-dependent sink term $\mu$ preserves the analytical tractability of the framework, merely introducing a path-dependent exponential weighting factor within the hereditary integral.
By using the PM equations, Eq. (\ref{eq:survprob}) can be written:
\begin{equation}
\mathcal{P}_{surv}(\mathcal{T}, e, e_0) = \exp \left( - \frac{15}{152\pi} {\Theta}^{-5/3} \frac{\mathcal{T}^{8/3}}{\gamma(e)} \int_{e}^{e_0} 
\frac{\mu(\mathcal{T}(x), x, t-\Delta\tau(x;e)) \gamma(x)}{g(x)} dx \right)~.
\label{eq:app_surv_explicit}
\end{equation}

This form is analytically transparent and ready for numerical implementation.

\section{Step-by-Step Jacobian derivation}
\label{app:jacobian}

In this appendix, we derive the inverse Jacobian determinant $J^{-1} = \det {\displaystyle \frac{\partial(\mathcal{T}_0, e_0)}{\partial(\mathcal{T}, e)}}$ 
required for the population density transformation. The independent variables are the current observed state $(\mathcal{T}, e)$, 
while the birth variables $(\mathcal{T}_0, e_0)$ are determined by the look-back time $\tau$ (treated as constant for the differential mapping) and the adiabatic invariant $C$.

Throughout this appendix, and in accordance with the main text, an overdot denotes a derivative with respect to time $t$, whereas a prime indicates a derivative with respect to the eccentricity $e$.

\subsection{Definitions and constraints}
Limited to this appendix, let us define the following recurring parameter in the equations: 
\begin{equation}
\bar{T}_c =\frac{5}{128\pi} \, \Theta^{-5/3}\,\, .
\end{equation}
The orbital evolution is governed by the following fundamental relations:
\begin{enumerate}
    \item \textit{Adiabatic invariant $C$:} 
    \begin{equation}
        C = \frac{\mathcal{T}^{8/3}}{\gamma(e)} = \frac{\mathcal{T}_0^{8/3}}{\gamma(e_0)} \implies \mathcal{T}_0 = \mathcal{T} \left[ \frac{\gamma(e_0)}{\gamma(e)} \right]^{3/8}~.
        \label{eq:app_invariant}
    \end{equation}
    \item \textit{Temporal constraint (Look-back time):}
    \begin{equation}
        \tau = \bar{T}_c C \left[ \Gamma(e_0^2) - \Gamma(e^2) \right]~.
        \label{eq:app_time}
    \end{equation}
    \item \textit{Eccentricity drift rate:} from Eq. \eqref{eq:app_time} involving  $\Gamma$, the time derivative is:
    \begin{equation}
        |\dot{e}| = \left( \bar{T}_c C \frac{d\Gamma(e^2)}{de} \right)^{-1}~.
        \label{eq:app_edot}
    \end{equation}
\end{enumerate}

\subsection{Step 1: Partial derivatives of the birth eccentricity \texorpdfstring{$e_0$}{e0}}

Differentiating the temporal constraint \eqref{eq:app_time} with respect to the observed variables while holding $\tau$ constant.

\textbf{1.a Derivative with respect to $\mathcal{T}$:}

\begin{equation}
    0 = \frac{\partial (\bar{T}_c C)}{\partial \mathcal{T}} [\Gamma(e_0^2) - \Gamma(e^2)] + \bar{T}_c C \left( \frac{d\Gamma(e_0^2)}{de_0} \frac{\partial e_0}{\partial \mathcal{T}} \right)~.
\end{equation}

Using ${\displaystyle \frac{\partial C}{\partial \mathcal{T}} = \frac{8}{3} \frac{C}{\mathcal{T}}}$ and substituting \eqref{eq:app_time} and \eqref{eq:app_edot}:
\begin{equation}
    0 = \frac{8}{3} \frac{\tau}{\mathcal{T}} + \frac{1}{|\dot{e}_0|} \frac{\partial e_0}{\partial \mathcal{T}} \implies \frac{\partial e_0}{\partial \mathcal{T}} = - \frac{8}{3} \frac{\tau}{\mathcal{T}} |\dot{e}_0|~.
\end{equation}

\textbf{1.b Derivative with respect to $e$:}
\begin{equation}
    0 = \frac{\partial (\bar{T}_c C)}{\partial e} [\Gamma(e_0^2) - \Gamma(e^2)] + \bar{T}_c
    C \left( \frac{d\Gamma(e_0^2)}{de_0} \frac{\partial e_0}{\partial e} - \frac{d\Gamma(e^2)}{de} \right)~.
\end{equation}

Using ${\displaystyle \frac{\partial C}{\partial e} = - C \frac{\gamma'(e)}{\gamma(e)}}$, we get:
\begin{equation}
    0 = - \frac{\gamma'(e)}{\gamma(e)} \tau + \frac{1}{|\dot{e}_0|} \frac{\partial e_0}{\partial e} - \frac{1}{|\dot{e}|} \implies \frac{\partial e_0}{\partial e} = \frac{|\dot{e}_0|}{|\dot{e}|} + \tau \frac{\gamma'(e)}{\gamma(e)} |\dot{e}_0|~.
\end{equation}
In this appendix, the partial derivative with respect to eccentricity $\frac{\partial \cdot}{\partial e} $ will also be denoted by $'$ for brevity.

\subsection{Step 2: Partial derivatives of the birth period $\mathcal{T}_0$}

Differentiating $\mathcal{T}_0 = \mathcal{T} [\gamma(e_0)/\gamma(e)]^{3/8}$ via the chain rule, we get:
\begin{align}
    \frac{\partial \mathcal{T}_0}{\partial \mathcal{T}} &= \frac{\mathcal{T}_0}{\mathcal{T}} + \left( \frac{3 \mathcal{T}_0 \gamma'(e_0)}{8 \gamma(e_0)} \right) \frac{\partial e_0}{\partial \mathcal{T}}~, \\
    \frac{\partial \mathcal{T}_0}{\partial e} &= - \frac{3 \mathcal{T}_0 \gamma'(e)}{8 \gamma(e)} + \left( \frac{3 \mathcal{T}_0 \gamma'(e_0)}{8 \gamma(e_0)} \right) \frac{\partial e_0}{\partial e} ~.
\end{align}

\subsection{Step 3: Determinant evaluation and cancellation of $\tau$}

The inverse Jacobian determinant is $J^{-1} = {\displaystyle \frac{\partial \mathcal{T}_0}{\partial \mathcal{T}} \frac{\partial e_0}{\partial e} - \frac{\partial \mathcal{T}_0}{\partial e} \frac{\partial e_0}{\partial \mathcal{T}}}$. 
Let ${\displaystyle K = \frac{3 \mathcal{T}_0 \gamma'(e_0)}{8 \gamma(e_0)}}$. Substituting the expressions:
\begin{equation}
    J^{-1} = \left( \frac{\mathcal{T}_0}{\mathcal{T}} + K \frac{\partial e_0}{\partial \mathcal{T}} \right) \frac{\partial e_0}{\partial e} - \left( - \frac{3 \mathcal{T}_0 \gamma'(e)}{8 \gamma(e)} + K \frac{\partial e_0}{\partial e} \right) \frac{\partial e_0}{\partial \mathcal{T}}~.
\end{equation}
and expanding the terms, the cross-products involving $K$ cancel exactly, we are left with:
\begin{equation}
    J^{-1} = \frac{\mathcal{T}_0}{\mathcal{T}} \frac{\partial e_0}{\partial e} + \frac{3}{8} \frac{\mathcal{T}_0 \gamma'(e)}{\gamma(e)} \frac{\partial e_0}{\partial \mathcal{T}}~.
\end{equation}

Finally, substituting the explicit derivatives from Step 1:
\begin{equation}
    J^{-1} = \frac{\mathcal{T}_0}{\mathcal{T}} \left( \frac{|\dot{e}_0|}{|\dot{e}|} + \tau \frac{\gamma'(e)}{\gamma(e)} |\dot{e}_0| \right) + \frac{3}{8} \frac{\mathcal{T}_0 \gamma'(e)}{\gamma(e)} \left( - \frac{8}{3} \frac{\tau}{\mathcal{T}} |\dot{e}_0| \right)~.
\end{equation}
and expanding the second part of the sum ($3/8 \times 8/3 = 1$), we get:
\begin{equation}
    J^{-1} = \frac{\mathcal{T}_0 |\dot{e}_0|}{\mathcal{T} |\dot{e}|} + \left[ \frac{\mathcal{T}_0 \gamma'(e) \tau |\dot{e}_0|}{\mathcal{T} \gamma(e)} \right] - \left[ \frac{\mathcal{T}_0 \gamma'(e) \tau |\dot{e}_0|}{\mathcal{T} \gamma(e)} \right]~.
\end{equation}

The terms dependent on the look-back time $\tau$ vanish identically, yielding the result:
\begin{equation}
    J^{-1} = \frac{\mathcal{T}_0}{\mathcal{T}} \frac{|\dot{e}(\mathcal{T}_0, e_0)|}{|\dot{e}(\mathcal{T}, e)|}~.
\end{equation}

This derivation proves that the Jacobian of the deterministic PM flow is independent of the explicit duration of the orbital evolution.

\section{Derivation of the cosmological population density}
\label{app:cosmo_derivation}

In this appendix, we provide the step-by-step derivation of the cosmological population density presented in Section \ref{sec:cosmological}. We start from the exact source-frame solution derived in Appendix A and apply the appropriate redshift transformations to map the distribution into the detector frame.

\subsection*{C.1 Transformation of physical quantities}
Let subscript $s$ denote quantities in the source frame (where the binary forms and evolves) and subscript $obs$ denote quantities in the observer/detector frame at redshift $z$.
The fundamental transformations due to cosmic expansion are:

\begin{enumerate}
    \item \textbf{Time and period dilation:}
    physical time intervals and orbital periods are dilated by the redshift factor $(1+z)$.
    \begin{equation}
        dt_{obs} = dt_s (1+z) \, , \quad \mathcal{T}_{obs} = \mathcal{T}_s (1+z) \implies \mathcal{T}_s = \frac{\mathcal{T}_{obs}}{1+z} \, .
        \label{eq:period_scaling}
    \end{equation}
    
    \item \textbf{Mass parameter scaling:}
    The characteristic gravitational time-scale $\Theta$  scales linearly with mass. Since the observed masses are redshifted as $M_{obs} = M_s(1+z)$, the parameter transforms as:
    \begin{equation}
        \Theta_{obs} = \Theta_s (1+z) \implies \Theta_s = \frac{\Theta_{obs}}{1+z} \, .
        \label{eq:mass_scaling}
    \end{equation}
    
    \item \textbf{Density conservation:}
    the number of objects $dN$ is an invariant. The population density $\rho$ is defined such that $dN = \rho \, d\mathcal{T} \, de$. Therefore, the density in the observer frame is related to the source density by the Jacobian of the period transformation:
    \begin{equation}
        \rho_{obs} = \rho_s \frac{d\mathcal{T}_s}{d\mathcal{T}_{obs}} = \frac{\rho_s}{1+z} \, .
        \label{eq:density_jacobian}
    \end{equation}
\end{enumerate}

\subsection*{C.2 Explicit derivation of the scaling factor}
We begin with the explicit form of the source-frame density $\rho_s$, analogous to Eq. \eqref{eq:final_rho_explicit} in Appendix A:
\begin{equation}
    \rho_s(\mathcal{T}_s, e, t_s) = \frac{15}{152\pi} \Theta_s^{-5/3} \frac{\mathcal{T}_s^{8/3} h(e)}{\gamma(e)} \int_{e}^{e_{max}} \eta_s (\mathcal{T}_{0,s}, e_0, t_{birth,s})
     \gamma(e_0)^{3/8} \mathcal{P}_{surv}(\mathcal{T}_{s},e, e_0)  \, de_0 \, .
\end{equation}

For obtaining $\rho_{obs}$, we substitute the scaling relations, Eqs. (\ref{eq:period_scaling}, \ref{eq:mass_scaling}) into the pre-factor terms of $\rho_s$, and apply the density Jacobian (\ref{eq:density_jacobian}).

\begin{enumerate}
\item{{\bf The Jacobian and mass term}:
\begin{align}
    \frac{1}{1+z} \left( \Theta_s^{-5/3} \right) &= \frac{1}{1+z} \left( \frac{\Theta_{obs}}{1+z} \right)^{-5/3} \nonumber \\
    &= \frac{1}{1+z} \Theta_{obs}^{-5/3} (1+z)^{5/3} \nonumber \\
    &= \Theta_{obs}^{-5/3} (1+z)^{2/3} \, .
\end{align}
}

\item{\bf{The period term}:

\begin{equation}
    \mathcal{T}_s^{8/3} = \left( \frac{\mathcal{T}_{obs}}{1+z} \right)^{8/3} = \mathcal{T}_{obs}^{8/3} (1+z)^{-8/3} \, .
\end{equation}
}

\item{{\bf Combined pre-factor}: multiplying the results of steps 1 and 2, we find the global scaling factor for the density $\rho_{obs}$:
\begin{equation}
    \frac{1}{1+z} \left( \Theta_s^{-5/3} \right) \mathcal{T}_s^{8/3} = 
    \left[ \Theta_{obs}^{-5/3} (1+z)^{2/3} \right] \times \left[ (1+z)^{-8/3} \right]  \mathcal{T}_{obs}^{8/3} = \Theta_{obs}^{-5/3} (1+z)^{-2}  \mathcal{T}_{obs}^{8/3}\, .
\end{equation}
This is the  factor $(1+z)^{-2}$ appearing in Eq. \eqref{eq:rhocosmo_final} by mean of Eq.\eqref{eq:Cprefactor} in the main text. 
}
\end{enumerate}

\subsection*{C.3 Time dilation in the history integral}
The hereditary integral depends on the formation history at the birth epoch $t_{birth,s}$. This must be evaluated by mapping the observed time back to the source frame.

The source-frame look-back time $\tau_s$ (time elapsed since formation) for a binary observed with eccentricity $e$ having started at $e_0$ is given by the PM dynamics, Eq. (15):
\begin{equation}
    \tau_s(e_0, e) = \frac{5}{128\pi} \Theta_{s}^{-5/3} \frac{\mathcal{T}_{s}^{8/3}}{\gamma(e)} \left[ \Gamma(e_0^2) - \Gamma(e^2) \right] \, .
\end{equation}
By substituting the observed quantities $\Theta_{obs}$ and $\mathcal{T}_{obs}$, the redshift factors cancel partially, leaving a single time-dilation factor:
\begin{equation}
    \tau_s(e_0, e) = \frac{1}{1+z} \left( \frac{5}{128\pi} \Theta_{obs}^{-5/3} \frac{\mathcal{T}_{obs}^{8/3}}{\gamma(e)} \left[ \Gamma(e_0^2) - \Gamma(e^2) \right] \right) \, .
\end{equation}
The term inside the round brackets is $\tau_{obs}(e_0, e)$, the lookback time in the observer frame.
Thus, the formation time in the source frame is:
\begin{equation}
    {\displaystyle t_{birth,s} = t_s(z) - \frac{\tau_{obs}(e_0, e)}{1+z} \, ,}
\end{equation}
where $t_s(z)$ is the age of the universe at redshift $z$.

\subsection*{C.4 Final expression}
Collecting all terms, the fully explicit cosmological population density is:

\begin{align}
    \rho_{obs}(\mathcal{T}_{obs}, e, t_{obs}|z) &= \frac{15}{152\pi (1+z)^2 \Theta_{obs}^{5/3}} \frac{\mathcal{T}_{obs}^{8/3} h(e)}{\gamma(e)} \times \nonumber \\[10pt]
    & \int_{e}^{e_{max}} \eta_s \left( \mathcal{T}_{0,s}, \, e_0, \, t_{birth,s} \right) \, \gamma(e_0)^{3/8} \, \mathcal{P}_{surv}(\mathcal{T}_{s},e, e_0)  \, de_0 \, ,
\end{align}
where the source-frame birth period $\mathcal{T}_{0,s}$ is reconstructed from observables as:
\begin{equation}
    \mathcal{T}_{0,s} = \frac{\mathcal{T}_{obs}}{1+z} \left[\frac{\gamma(e_0)}{\gamma(e)}\right]^{3/8} \, .
\end{equation}
Similar considerations on the survival probability term $\mathcal{P}_{surv}$ allow us to write Eq. \eqref{eq:psurv_explicit_cosmo}.

\section{Numerical implementation and convergence checks}
\label{app:numerical_checks}

This appendix documents the numerical evaluation of the controlled
PM benchmark and the checks performed using a separate numerical
implementation of its equations.
The purpose is to verify the time-dependent population transport
under the prescribed source history.

We specify the inversion procedures, integration boundaries,
endpoint treatment, and quadrature settings, and report
quadrature-order convergence tests and independent checks of
the analytical ingredients. We also reconstruct the crossing
statistics directly from the injection distribution, using the
established analytical PM trajectories without the population-density
formula or its phase-space Jacobian. The reconstructed rates are
compared with the density-derived fluxes, and a cumulative
crossing-number balance is verified.

\subsection{Benchmark parameters and regularised integration}

The component masses are $M_1=M_2=40\,M_\odot$, with
$GM_\odot=1.3271244\times10^{20}\,\mathrm{m^3\,s^{-2}}$,
$c=299792458\,\mathrm{m\,s^{-1}}$, and
$1\,\mathrm{yr}=365.25\times86400\,\mathrm{s}$.
The source-period support is
$1\,\mathrm{day}\leq\mathcal T_0\leq10^5\,\mathrm{days}$.
We use the log-flat period distribution, thermal eccentricity distribution,
and delayed exponential source history specified in the main text, with
$t=13\,\mathrm{Gyr}$, $t_{\rm start}=0.2\,\mathrm{Gyr}$,
$\tau_{\rm dep}=2\,\mathrm{Gyr}$, and $\mathcal P_{\rm surv}=1$.
The available evolution time is therefore $12.8\,\mathrm{Gyr}$.

The crossing surfaces are $\mathcal T=2000\,\mathrm{s}$ and
$0.2\,\mathrm{s}$, defined respectively by the second orbital harmonic
$f_2=2/\mathcal T=1\,\mathrm{mHz}$ and $10\,\mathrm{Hz}$,
and the adopted absorbing boundary
$\mathcal T_{\rm ISCO} \simeq 0.036387\,\mathrm{s}$.
The first two surfaces are reference-period surfaces; their definitions do
not impose a detector selection function.

For the graphical representation in Fig.~\ref{fig:topography},
the density is sampled on a $300\times300$ grid,
logarithmically spaced in orbital period over
$10^{-5}\leq\mathcal T/{\rm yr}\leq500$ and uniformly
spaced in eccentricity over $0\leq e\leq1$.

To resolve birth eccentricities close to unity, we use
\begin{equation}
 w=-\ln(1-e_0^2),\qquad e_0^2=-\operatorname{expm1}(-w).
 \label{eq:check_w}
\end{equation}
The invariant is evaluated in logarithmic form,
\begin{equation}
 \ln\gamma(e_0)=\frac{24}{19}\ln(1-e^{-w})+4w
 +\frac{3480}{2299}\ln\!\left[1+\frac{121}{304}(1-e^{-w})\right].
 \label{eq:check_loggamma}
\end{equation}
Here $e^{-w}$ denotes the exponential function, rather than an orbital
eccentricity. 
In the implementation, the standard mathematical library functions $\mathrm{expm1}(x) \equiv e^x - 1$ and $\mathrm{log1p}(x) \equiv \ln(1 + x)$
(available across standard C/C99, Fortran and Python environments) are used to prevent loss of precision
(catastrophic cancellation) for small arguments $|x| \ll 1$.
The source-period boundaries are obtained by solving for $\ln w$ with
a bracketed Brent algorithm and absolute root tolerance $5\times10^{-14}$
in that variable. The invariant inversion uses
$-300\leq\ln w\leq\ln200$; these are numerical brackets, rather than
physical eccentricity cuts. The causal boundary is solved separately
between the allowed source-period boundaries, with the same root tolerance.
The source integral vanishes if the causal and source-support intervals
have no overlap.
Parameterising the hereditary integral by birth eccentricity also avoids
inverting the time-of-flight relation at every quadrature point: the delay
is evaluated directly along the characteristic, while root finding is used
to determine the integration boundaries.

The time-of-flight primitive is the same function introduced in
Ref.~\cite{Pierro1996NuovoCimento} and subsequently considered from
a computational perspective in Ref.~\cite{Pierro2002}.
For the present numerical checks, its defining integral is rewritten
in the regularised variable $w=-\ln(1-e_0^2)$ as
\begin{equation}
 \Gamma(e_0^2)=\frac{24}{19}\int_0^w
 (1-e^{-u})^{5/19}e^{u/2}
 \left[1+\frac{121}{304}(1-e^{-u})\right]^{1181/2299}\,du.
 \label{eq:check_primitive_w}
\end{equation}
Efficient evaluation and inversion of this function, which belongs to the class of hypergeometric functions, can build on the
techniques already developed in
Refs.~\cite{Pierro1996NuovoCimento,Pierro2002}, including inverse-series
representations and Pad\'e approximants with symbolically computed
coefficients. The interval $e\leq0.9$ examined for the particular
approximants reported there is not a fundamental restriction of
the approach. Local expansions about the singular endpoint provide
a route to extending these techniques to the extreme-eccentricity
regime, by separating the singular behaviour before approximating
the remaining factors. 

After scaling $u=wv$, an $n$-point Gauss--Jacobi rule treats the
$v^{5/19}$ endpoint weight. When two primitive arguments satisfy
$w-w_e<10^{-3}w_e$, where $w_e=-\ln(1-e^2)$ for the current
eccentricity, their difference is instead evaluated directly over
$[w_e,w]$, using a 16-point Gauss--Legendre rule. This avoids subtracting
nearly equal primitive values. The source-history integral over its allowed
$w$ interval is evaluated with an $n$-point Gauss--Legendre rule, including
the transformed thermal measure $2e_0\,de_0=e^{-w}\,dw$.

For each reference surface, define the normalised differential crossing flux
and its integral by
\begin{equation}
 q(\mathcal T,e,t)=\frac{\rho(\mathcal T,e,t)}{N_{\rm tot}}
                   |\dot{\mathcal T}|,
 \qquad
 \hat{\mathcal R}(\mathcal T,t)=\int_0^1 q(\mathcal T,e,t)\,de.
 \label{eq:check_flux_definition}
\end{equation}
The eccentricity integrals use adaptive quadrature with relative tolerance
$5\times10^{-7}$. The first bin, $e<0.1$, is integrated in
$\ell=\ln e$ over $-35\leq\ell<\ln0.1$, with absolute tolerance
$10^{-22}\,\mathrm{yr^{-1}}$ and subdivision limit 120; the peak location
is supplied as an interior breakpoint. The remaining bins use $e$ directly,
absolute tolerance $10^{-24}\,\mathrm{yr^{-1}}$, and subdivision limit 80.
In logarithmic coordinates the integrand is $q(e)e$, preserving the
measure $de$. Values at $e=0$ are treated by the continuous limit. At
$e=1$, the implementation uses the analytical endpoint limit for these
surfaces, all of which satisfy $\mathcal T<\mathcal T_{\min}$:
\begin{equation}
 q(\mathcal T,1,t)=
 \frac{3\exp[-(t-t_{\rm start})/\tau_{\rm dep}]}
 {\tau_{\rm dep}\ln(\mathcal T_{\max}/\mathcal T_{\min})}
 \left(\frac{\mathcal T}{\mathcal T_{\min}}\right)^{2/3}
 \left[1-\left(\frac{\mathcal T_{\min}}{\mathcal T_{\max}}\right)^{2/3}\right].
 \label{eq:check_flux_endpoint}
\end{equation}

\subsection{Quadrature-order convergence of the crossing statistics}

Both $n$-point rules described above were evaluated with $n=64$, 128,
and 256. The 16-point rule for close primitive differences, root tolerances,
outer adaptive quadrature settings, and lower eccentricity limit were held
fixed. For successive orders we report
\begin{equation}
 \delta_R^{(n,2n)}=
 \left|\frac{\hat{\mathcal R}_{2n}}{\hat{\mathcal R}_{n}}-1\right|,
 \qquad
 \Delta_F^{(n,2n)}=\max_i|F_{i,2n}-F_{i,n}|,
 \label{eq:check_refinement_metrics}
\end{equation}
where $F_{i,n}$ is the percentage in eccentricity bin $i$, normalised
by the total crossing flux through the same surface. We use the six bins
$[0,0.1)$, $[0.1,0.3)$, $[0.3,0.5)$, $[0.5,0.7)$,
$[0.7,0.9)$, and $[0.9,1)$. The results of this refinement are reported in Table~\ref{tab:check_quadrature_convergence}.

\begin{table}[htbp]
\centering
\caption{Quadrature-order refinement of the independently evaluated crossing
statistics. $\Delta_F$ is in percentage points. Small changes measure
sensitivity to the two refined quadrature orders, rather than total numerical
error.}
\label{tab:check_quadrature_convergence}
\vspace{6pt}
\begin{tabular}{lccc}
\hline\hline
Surface & Refinement & $\delta_R$ & $\Delta_F$ \\
\hline
$f_2=1\,\mathrm{mHz}$ & $64\to128$ & $9.65\times10^{-14}$ & $1.71\times10^{-13}$ \\
                      & $128\to256$ & $1.08\times10^{-14}$ & $2.22\times10^{-16}$ \\
$f_2=10\,\mathrm{Hz}$ & $64\to128$ & $5.60\times10^{-14}$ & $6.51\times10^{-19}$ \\
                      & $128\to256$ & $9.77\times10^{-15}$ & $1.42\times10^{-14}$ \\
Adopted ISCO boundary & $64\to128$ & $5.91\times10^{-14}$ & $1.19\times10^{-18}$ \\
                      & $128\to256$ & $9.99\times10^{-15}$ & $5.96\times10^{-19}$ \\
\hline\hline
\end{tabular}
\end{table}
At $n=256$, the total normalised crossing fluxes at the
$f_2=1\,\mathrm{mHz}$ and $f_2=10\,\mathrm{Hz}$ reference surfaces
and at the adopted ISCO boundary are approximately
$3.34163943\times10^{-12}$,
$3.34164160\times10^{-12}$, and
$3.34164159\times10^{-12}\,\mathrm{yr^{-1}}$, respectively.
The corresponding fractions with $e<0.1$ are
$98.83379686\%$, $99.99727861\%$, and $99.99912612\%$.
These round to the values $98.8338\%$, $99.99728\%$, and
$99.99913\%$ reported in the main text.
The bin and cumulative percentages in
Table~\ref{tab:lisa_eccentricity_fractions} are rounded from
the same $n=256$ calculation.

The crossing integrals remain stable under refinement of both
quadrature orders. Further checks of the adaptive integration
tolerance and lower eccentricity limit, together with an independent
reconstruction of the crossing statistics from the injection
distribution, are reported in
Section~\ref{sec:source_to_boundary_check}.

\subsection{Independent checks of the analytical ingredients}

Symbolic substitution gives zero residual for the PM invariant identity,
the expression for $h(e)$, and the conversion of the semi-major-axis
evolution to the period equation. We also integrated the dimensionless PM
flow and its $2\times2$ variational matrix directly, using the DOP853 method
with relative tolerance $3\times10^{-12}$ and absolute tolerance
$2\times10^{-14}$. With the dimensionless coupling set to unity, the
initial states and integration intervals were
$(\mathcal T_0,e_0;\Delta t)=(1,0.2;0.08)$,
$(1,0.7;0.001)$, and $(2,0.95;10^{-5})$.
The numerical inverse determinants agree with the characteristic prediction
$J^{-1}=h(e)/h(e_0)$, equivalent to Eq.~\eqref{eq:iacobiano}, with relative
residuals $9.66\times10^{-15}$, $4.44\times10^{-16}$, and
$1.11\times10^{-16}$, respectively.

Separately, the $n=128$ evaluation of
Eq.~\eqref{eq:check_primitive_w} was compared with adaptive quadrature
using 40-decimal-digit arithmetic at
$w=10^{-8},\,0.05,\,0.5,\,3,\,15,\,40$.
The maximum relative discrepancy was $8.36\times10^{-14}$.
The derivative of the Appell representation was also checked against
$d\Gamma(e^2)/de=(48/19)\gamma(e)/g(e)$ at
$e=0.01,\,0.2,\,0.7$ using 45-decimal-digit arithmetic.
Finally, the ratio $\Gamma(e_0^2)/\gamma(e_0)$ approaches unity as
$e_0\to0$, recovering the circular lifetime despite the singularity of
direct substitution in the eccentric parameterisation. Numerically, this
ratio is $0.9996349354$ at $e_0=10^{-2}$ and $0.9999999635$ at
$e_0=10^{-4}$.

These direct integrations provide an independent check of the
analytical Jacobian along the sampled PM characteristics.
A separate population-level check is presented in
Section~\ref{sec:source_to_boundary_check}.

\subsection{Independent reconstruction of the crossing statistics}
\label{sec:source_to_boundary_check}

We performed a further check of the population-transport calculation
by reconstructing the crossing statistics directly from the injection
distribution. The trajectories and transit times are supplied by the
established analytical PM solution \cite{Pierro1996NuovoCimento,Pierro2002}. This calculation does not use
the population-density formula or its phase-space Jacobian:
it independently assembles the contributions of injected binaries
arriving at each reference-period surface.

\paragraph{Source-to-boundary calculation.}
Let $t_{\rm av}=t-t_{\rm start}$ and introduce the birth variables
\[
L=\ln(\mathcal T_0/\mathcal T_{\min}),
\qquad
r=1-e_0^2,
\qquad
\Lambda=\ln(\mathcal T_{\max}/\mathcal T_{\min}).
\]
For the adopted log-flat period distribution and thermal
eccentricity distribution, the normalised birth measure is
$dL\,dr/\Lambda$, with $0\leq L\leq\Lambda$ and $0\leq r\leq1$,
where the $r$ integral is taken with positive orientation.

For a reference period $\mathcal T_f$, denote the transit time
from birth to that surface by $\tau_f(L,r)$ and the corresponding
arrival eccentricity by $e_f(L,r)$. If $\chi_i(e_f)$ selects
eccentricity bin $i$, its normalised instantaneous crossing rate is
\begin{equation}
\hat{\mathcal R}_i(t)
=
\frac{1}{\Lambda}
\int_0^\Lambda dL
\int_0^1 dr\,
\frac{\exp[-(t_{\rm av}-\tau_f)/\tau_{\rm dep}]}
     {\tau_{\rm dep}}\,
H(t_{\rm av}-\tau_f)\,
\chi_i(e_f).
\label{eq:arrival_bin_rate}
\end{equation}
Thus, each contribution is weighted by the source evaluated at
the injection epoch $t-\tau_f$. The Heaviside factor enforces
causality, while the integration domain imposes the prescribed
source-period support.

The integration intervals associated with the arrival bins are
mapped to birth eccentricity using the PM invariant. We use
Gauss--Legendre quadrature in $L$ and $r$, with 32, 64, and 128
nodes in each variable. 
The outer integral is split at birth periods for which the
transit time along an arrival-bin boundary equals $t_{\rm av}$,
including the corresponding transition in the circular limit.

Since the Gaussian nodes lie inside the
integration intervals, the endpoint $r=0$, corresponding to
$e_0=1$, requires no imposed high-eccentricity cutoff.
The orbital primitive is evaluated with 128 Gauss--Jacobi nodes;
increasing this number to 256 changes the reconstructed total
rates by less than $10^{-15}$ relatively.

\paragraph{Comparison with the density-derived flux.}
For the comparison, the eccentricity integration of the
density-derived flux was refined to relative tolerance
$10^{-11}$, with absolute tolerances
$10^{-28}\,\mathrm{yr^{-1}}$ in the first bin and
$10^{-30}\,\mathrm{yr^{-1}}$ in the remaining bins.
Extending the lower logarithmic eccentricity limit from
$\ln e=-35$ to $-45$ changed the total rates by less than
$1.1\times10^{-14}$ relatively.

The source-to-boundary reconstruction and the density-derived
calculation agree within $2.4\times10^{-13}$ relatively for the
total crossing rates at all three reference surfaces.
The maximum absolute difference between their bin percentages
is $2.3\times10^{-13}$ percentage points.
The reconstructed fractions with $e<0.1$ are
$98.83379686\%$ at $f_2=1\,\mathrm{mHz}$,
$99.99727861\%$ at $f_2=10\,\mathrm{Hz}$, and
$99.99912612\%$ at the adopted ISCO boundary.
These reproduce the rounded values reported in the main text.
The small residuals quantify agreement between two population
calculations sharing the same established orbital dynamics.

The differential profiles were additionally checked by dividing
narrow-bin arrival rates by their eccentricity widths.
Four eccentricities were examined at each surface: the peak
location and $e=0.01$, $0.5$, and $0.9$.
Halving the relative bin half-width from $0.002$ to $0.001$
reduced the discrepancy with the pointwise density-derived
flux by approximately a factor of four.
At the smaller width, the largest relative discrepancy was
$2.86\times10^{-6}$, consistent with finite-bin averaging.

\paragraph{Cumulative crossing-number balance.}
At the $f_2=1\,\mathrm{mHz}$ surface, we also compared the cumulative
number of arrivals with the time integral of the density-derived
crossing flux. Direct integration over the injection epochs gives
\begin{equation}
\hat N_{\rm cross}^{\rm arrival}(t)
=
\frac{1}{\Lambda}
\int_0^\Lambda dL
\int_0^1 dr\,
\left[
1-\exp\!\left(
-\frac{t_{\rm av}-\tau_f}{\tau_{\rm dep}}
\right)
\right]
H(t_{\rm av}-\tau_f).
\label{eq:arrival_cumulative_count}
\end{equation}
This is compared with
\begin{equation}
\hat N_{\rm cross}^{\rm flux}(t)
=
\int_0^{t_{\rm av}}
\hat{\mathcal R}(\mathcal T_f,t_{\rm start}+u)\,du,
\label{eq:flux_cumulative_count}
\end{equation}
where $\hat{\mathcal R}$ is obtained from the population density.

At $t=13\,\mathrm{Gyr}$, the direct arrival count is
\[
\hat N_{\rm cross}^{\rm arrival}=0.2556850495682.
\]
The temporal integral is split at the circular transit time
from $\mathcal T_{\min}$ to $\mathcal T_f$,
approximately $1.26860077\times10^8\,\mathrm{yr}$.
The relative discrepancy decreases as the Gauss--Legendre
quadrature on each time interval is refined, as reported in Table~\ref{tab:crossing_discrepancy}.
With 64 nodes per interval, the time-integrated flux gives
$\hat N_{\rm cross}^{\rm flux}=0.2556850642800$.
This agreement checks the cumulative accounting of binaries
crossing the reference surface through two different
population calculations.
\begin{table}[htbp]
\centering
\caption{Relative crossing-number discrepancy as a function of the number of nodes per time interval used in the Gauss--Legendre quadrature.}
\label{tab:crossing_discrepancy}
\vspace{6pt}
\begin{tabular}{cc}
\hline\hline
Nodes per time interval
& Relative crossing-number discrepancy \\
\hline
16 & $2.54\times10^{-5}$ \\
32 & $3.58\times10^{-7}$ \\
64 & $5.75\times10^{-8}$ \\
\hline\hline
\end{tabular}
\end{table}


\begin{thebibliography}{99}


\bibitem{Abbott2016} 
Abbott, B.P., et al. (LIGO Scientific Collaboration and Virgo Collaboration), 
\textit{Observation of gravitational waves from a binary black hole merger}, 
Phys. Rev. Lett. \textbf{116}, 061102 (2016).
\href{https://doi.org/10.1103/PhysRevLett.116.061102}{DOI: 10.1103/PhysRevLett.116.061102}

\bibitem{AbbottR2023} 
Abbott, R., et al. (LIGO Scientific Collaboration, Virgo Collaboration, and KAGRA Collaboration), 
\textit{GWTC-3: Compact binary coalescences observed by LIGO and Virgo during the second part of the third observing run}, 
Phys. Rev. X \textbf{13}, 041039 (2023).
\href{https://doi.org/10.1103/PhysRevX.13.041039}{DOI: 10.1103/PhysRevX.13.041039}

\bibitem{PetersMathews1963}
Peters, P.~C., Mathews, J.,
\textit{Gravitational radiation from point masses in a Keplerian orbit},
Phys. Rev. \textbf{131}, B435 (1963).
\href{https://doi.org/10.1103/PhysRev.131.435}{DOI: 10.1103/PhysRev.131.B435}.

\bibitem{Peters1964} 
Peters, P.~C., 
\textit{Gravitational radiation and the motion of two point masses}, 
Phys. Rev. \textbf{136}, B1224 (1964).
\href{https://doi.org/10.1103/PhysRev.136.B1224}{DOI: 10.1103/PhysRev.136.B1224}

\bibitem{Pierro1996ApJ} 
Pierro, V., Pinto, I.~M., 
\textit{Steady state population statistics of compact binary stars}, 
Astrophys. J. \textbf{469}, 272 (1996).
\href{https://doi.org/10.1086/177777}{DOI: 10.1086/177777}

\bibitem{Breivik2020} 
Breivik, K., et al., 
\textit{COSMIC: an open-source binary population synthesis suite}, 
Astrophys. J. \textbf{898}, 71 (2020).
\href{https://doi.org/10.3847/1538-4357/ab9d85}{DOI: 10.3847/1538-4357/ab9d85}

\bibitem{TeamCOMPAS2022} 
Riley, J., et al. (Team COMPAS), 
\textit{Rapid stellar and binary population synthesis with COMPAS}, 
Astrophys. J. Suppl. \textbf{258}, 34 (2022).
\href{https://doi.org/10.3847/1538-4365/ac416c}{DOI: 10.3847/1538-4365/ac416c}

\bibitem{Spera2019} 
Iorio, G., Mapelli, M., Costa, G., Spera, M., et al., 
\textit{Compact object mergers: exploring uncertainties from stellar and binary evolution with SEVN}, 
Mon. Not. Roy. Astron. Soc. \textbf{524}, 426 (2023).
\href{https://doi.org/10.1093/mnras/stad1630}{DOI: 10.1093/mnras/stad1630}

\bibitem{Eldridge2017} 
Eldridge, J.J., Stanway, E.R., Xiao, L., McClelland, L.A.S., et al., 
\textit{Binary population and spectral synthesis version 2.1: explaining the ionising spectra of galaxies}, 
Publ. Astron. Soc. Australia \textbf{34}, e058 (2017).
\href{https://doi.org/10.1017/pasa.2017.51}{DOI: 10.1017/pasa.2017.51}

\bibitem{ChristianLoeb2017}
Christian, P., Loeb, A.,
\textit{LISA detection of binary black holes in the Milky Way galaxy},
Mon. Not. Roy. Astron. Soc. \textbf{469}, 930--937 (2017).
\href{https://doi.org/10.1093/mnras/stx910}{DOI: 10.1093/mnras/stx910}.

\bibitem{Heggie1975} 
Heggie, D.C., 
\textit{Binary evolution in stellar dynamics}, 
Mon. Not. Roy. Astron. Soc. \textbf{173}, 729 (1975).
\href{https://doi.org/10.1093/mnras/173.3.729}{DOI: 10.1093/mnras/173.3.729}

\bibitem{Pierro1996NuovoCimento} 
Pierro, V., Pinto, I.M., 
\textit{Exact solution of Peters-Mathews equations for any orbital eccentricity}, 
Nuovo Cimento B \textbf{111}, 631 (1996).
\href{https://doi.org/10.1007/BF02726655}{DOI: 10.1007/BF02726655}

\bibitem{Pierro2002} 
Pierro, V., Pinto, I.M., Spallicci, A.D.A.M., 
\textit{Computation of hyper$^n\!$geometric functions for gravitationally radiating binary stars}, 
Mon. Not. Roy. Astron. Soc. \textbf{334}, 855 (2002).
\href{https://doi.org/10.1046/j.1365-8711.2002.05557.x}{DOI: 10.1046/j.1365-8711.2002.05557.x}


\bibitem{Madau2014} 
Madau, P., Dickinson, M., 
\textit{Cosmic star formation history}, 
Ann. Rev. Astron. Astrophys. \textbf{52}, 415 (2014).
\href{https://doi.org/10.1146/annurev-astro-081811-125615}{DOI: 10.1146/annurev-astro-081811-125615}

\bibitem{Planck2018} 
Aghanim, N., et al. (Planck Collaboration), 
\textit{Planck 2018 results. VI. Cosmological parameters}, 
Astron. Astrophys. \textbf{641}, A6 (2020). Erratum, Astron. Astrophys. \textbf{654}, C4 (2021). 
\href{https://doi.org/10.1051/0004-6361/201833910}{DOI: 10.1051/0004-6361/201833910}

\bibitem{Blanchet2014LivingRev}
Blanchet L., \textit{Gravitational radiation from post-Newtonian sources and inspiralling compact binaries}, Living Rev.\ Relativ.\ \textbf{17}, 2 (2014)
\href{https://link.springer.com/article/10.12942/lrr-2014-2}{DOI: 10.12942/lrr-2014-2}


\bibitem{Wasserman1991} 
Wasserman, I., Weinberg, M., 
\textit{Wide binaries in the Woolley catalog}, 
Astrophys. J. \textbf{382}, 149 (1991).
\href{https://doi.org/10.1086/170704}{DOI: 10.1086/170704}

\bibitem{Heggie2003} 
Heggie, D., Hut, P., 
\textit{The gravitational million-body problem: a multidisciplinary approach to star cluster dynamics}, 
(Cambridge University Press, Cambridge, 2003). 
\href{https://doi.org/10.1017/CBO9781139164535} {DOI: 10.1017/CBO9781139164535}

\bibitem{Pierro2001} 
Pierro, V., Pinto, I.M., Spallicci, A.D., Laserra, E., Recano, F.,
\textit{Fast and accurate computational tools for gravitational waveforms from binary stars with any orbital eccentricity}, Mon. Not. Roy. Astron. Soc. \textbf{325}, 358 (2001). 
\href{https://doi.org/10.1046/j.1365-8711.2001.04442.x}{DOI: 10.1046/j.1365-8711.2001.04442.x}


\bibitem{Schwarzschild-1916}
Schwarzschild, K., \textit {Uber das Gravitationsfeld eines Massenpunktes nach der Einsteinschen Theorie}, Sitzungsber. Preu{\ss}. Akad. Wissenschaften Berlin, Phys.-Math. Kl., 189 (1916).

\bibitem{Droste-1917}
Droste, J., \textit{Het veld van een enkel centrum in Einstein's theorie der zwaartekracht, en de beweging van een stoffelijk punt in dat veld}, Kon. Ned. Ak. Wet., Amsterdam, Wis- en Natuurkundige Afd. (Dutch) \textbf {25}, 163 (1917, communicated 27 May 1916); 
{K}on. Ned. Ak. Wet., Amsterdam, Wis- en Natuurkundige Afd. (English) \textbf{19}, 197 (1917).

\bibitem{Rothman-2002} 
Rothman, T., 
\textit{Editor's note: the field of a single centre in Einstein's theory of gravitation, and the motion of a particle in that field}, 
Gen. Rel. Grav. \textbf{34}, 1541 (2002).
\href{https://doi.org/10.1023/A:1020795205829}{DOI: 10.1023/A:1020795205829}


\bibitem{PrudnikovVol3}
Prudnikov A~P, Brychkov Yu~A and Marichev O~I 1990 \textit{Integrals and Series, Vol.~3: More Special Functions} (New York: Gordon and Breach) ISBN~978-2-88124-763-4

\bibitem{Bera2025} 
Bera, S., Pathak, T., 
\textit{Analytic continuations and numerical evaluation of the Appell F1, F3, Lauricella and Saran functions}, 
Comput. Phys. Commun. \textbf{306}, 109386 (2025).
\href{https://doi.org/10.1016/j.cpc.2024.109386}{DOI: 10.1016/j.cpc.2024.109386}

\bibitem{CutlerKennefickPoisson1994}
Cutler, C., Kennefick, D., Poisson, E.,
\textit{Gravitational radiation reaction for bound motion around
a Schwarzschild black hole},
Phys. Rev. D \textbf{50}, 3816 (1994).
\href{https://doi.org/10.1103/PhysRevD.50.3816}{DOI:10.1103/PhysRevD.50.3816}


\bibitem{LhostCompere2025}
Lhost, G., Comp\`ere, G.,
\textit{Approach to the separatrix with eccentric orbits},
SciPost Phys. Core \textbf{8}, 059 (2025).
\href{https://doi.org/10.21468/SciPostPhysCore.8.3.059}
{DOI: 10.21468/SciPostPhysCore.8.3.059}.


\bibitem{EvansPDE} 
Evans, L.C., 
\textit{Partial Differential Equations}, 
(American Mathematical Society, Rhode Island, 2010).
\href{https://doi.org/10.1090/gsm/019}{DOI: 10.1090/gsm/019}

\bibitem{CourantHilbert} 
Courant, R., \& Hilbert, D., 
\textit{Methods of Mathematical Physics, Vol. 2}, 
(Wiley-Interscience, 1962).
\href{https://doi.org/10.1002/9783527617210}{DOI: 10.1002/9783527617210}



\bibitem{Peebles1993}
Peebles, P.J.E., 
\textit{Principles of Physical Cosmology} 
(Princeton University Press, Princeton, 1993).

\bibitem{bonetti-dossantosfilho-helayelneto-spallicci-2017}
Bonetti, L., dos Santos Filho, L.R.,  Helay{\"e}l-Neto J.A., Spallicci, A.D.A.M., {\it Effective photon mass from Super and Lorentz symmetry breaking}, Phys. Lett. B {\bf 764}, 203 (2017).
\href{https://doi.org/10.1016/j.physletb.2016.11.023}{DOI: 10.1016/j.physletb.2016.11.023}

\bibitem{bonetti-dossantosfilho-helayelneto-spallicci-2018}
Bonetti, L., dos Santos Filho, L.R.,  Helay{\"e}l-Neto J.A., Spallicci, A.D.A.M., {\it Photon sector analysis of {S}uper and {L}orentz symmetry breaking: effective photon mass, bi-refringence and dissipation}, Eur. Phys. J. C {\bf 78}, 811 (2018).
\href{https://doi.org/10.1140/epjc/s10052-018-6247-5}{DOI: 10.1140/epjc/s10052-018-6247-5}

\bibitem{Dib-HelayelNeto-Spallicci-2026}
Dib, A., Helay{\"e}l-Neto, J.A., Spallicci, A.D.A.M., {\it Generalised non-linear electrodynamics: classical picture and effective mass generation}, Eur. Phys. J. C {\bf 86}, 83 (2026).
\href{https://doi.org/10.1140/epjc/s10052-026-15308-9}{DOI: 10.1140/epjc/s10052-026-15308-9}

\bibitem{pippo} 
Casertano, S., et al. (H0DN Collaboration), 
\textit{The local distance network: a community consensus report on the measurement of the Hubble constant at 1\% precision}, 
Astron. Astrophys. To appear. 
\href{https://doi.org/10.1051/0004-6361/202557993}{DOI: https://doi.org/10.1051/0004-6361/202557993} 

\bibitem{Hubble} 
Perivolaropoulos, L., 
\textit{Hubble tension or distance ladder crisis?}, 
Phys. Rev. D \textbf{110}, 123518 (2024).
\href{https://doi.org/10.1103/PhysRevD.110.123518}{DOI: 10.1103/PhysRevD.110.123518}

\bibitem{Verde2019} 
Verde, L., Treu, T., Riess, A.G., 
\textit{Tensions between the early and late Universe}, 
Nat. Astron. \textbf{3}, 891 (2019).
\href{https://doi.org/10.1038/s41550-019-0902-0}{DOI: 10.1038/s41550-019-0902-0}

\bibitem{Spallicci} 
Spallicci, A.D.A.M., Benetti, M., Capozziello. S., 
\textit{Heisenberg limit at cosmological scales}, 
Found. Phys. \textbf{52}, 23 (2022).
\href{https://doi.org/10.1007/s10701-021-00531-z}{DOI: 10.1007/s10701-021-00531-z}

%
\bibitem{Zevin2021}
Zevin, M., Romero-Shaw, I.M., Kremer, K., Thrane, E., Lasky, P.D.,  
\textit{Implications of eccentric observations on binary black hole formation channels}, 
Astrophys. J. Lett. \textbf{921}, L43 (2021).
\href{https://doi.org/10.3847/2041-8213/ac32dc}{DOI: 10.3847/2041-8213/ac32dc}



\bibitem{Weatherford2020} 
Weatherford, N.C., Chatterjee, S., Rodriguez, C.L., Rasio, F.A., 
\textit{A dynamical survey of stellar-mass black holes in 50 Milky Way globular clusters}, 
Astrophys. J. \textbf{898}, 162 (2020).
\href{https://doi.org/10.3847/1538-4357/ab9f98}{DOI: 10.3847/1538-4357/ab9f98}


\bibitem{Rodriguez2016} 
Rodriguez, C.L., Chatterjee, S., Rasio, F.A., 
\textit{Binary black hole mergers from globular clusters}, 
Phys. Rev. D \textbf{93}, 084029 (2016).
\href{https://doi.org/10.1103/PhysRevD.93.084029}{DOI: 10.1103/PhysRevD.93.084029}



\bibitem{buscicchio2025} 
Buscicchio, R., Torrado, J., Caprini, C., Nardini, G., Karnesis, N., Pieroni, M., Sesana, A.,
\textit{Stellar-mass black-hole binaries in LISA: characteristics and complementarity with current-generation interferometers},
J. Cosmol. Astropart. Phys. \textbf{01}, 084 (2025).
\href{https://doi.org/10.1088/1475-7516/2025/01/084}{DOI: 10.1088/1475-7516/2025/01/084}

\bibitem{Benacquista2001}
Benacquista, M.J., Portegies Zwart, S., Rasio, F.A., 
\textit{LISA sources in globular clusters}, 
Class. Quantum Grav. \textbf{18}, 4025 (2001).
\href{https://doi.org/10.1088/0264-9381/18/19/308}{DOI: 10.1088/0264-9381/18/19/308}

%
\bibitem{Babak_2010}
Babak, S. et al., 
\textit{The mock LISA data challenges: from challenge 3 to challenge 4}, 
Class. Quantum Grav. \textbf{27}, 084009 (2010).
\href{https://doi.org/10.1088/0264-9381/27/8/084009}{DOI: 10.1088/0264-9381/27/8/084009}

\bibitem{Spallicci-2013}
Spallicci, A.D.A.M.,  
\textit{On the complementarity of pulsar timing and space laser interferometry for the individual detection of supermassive black hole binaries}, 
Astrophys. J. \textbf{764}, 187 (2013).
\href{https://doi.org/10.1088/0004-637X/764/2/187}{DOI: 10.1088/0004-637X/764/2/187}




\bibitem{Mandel2010} 
Mandel, I., O'Shaughnessy, R., 
\textit{Compact binary coalescences in the band of ground-based gravitational-wave detectors},
Class. Quantum Grav. \textbf{27}, 114007 (2010).
\href{https://doi.org/10.1088/0264-9381/27/11/114007}{DOI: 10.1088/0264-9381/27/11/114007}

\bibitem{Bavera2023}
Bavera, S.S., Fishbach M., Zevin, M., Zapartas, E., Fragos, T., 
\textit{The $\chi_{eff}$-z correlation of field binary black hole mergers and how 3G gravitational-wave detectors can constrain it}, 
Astron. Astrophys. \textbf{665}, A59 (2022).
\href{https://doi.org/10.1051/0004-6361/202243724}{DOI: 10.1051/0004-6361/202243724}

%
\bibitem{Cokelaer_2009}
Cokelaer, T., Pathak, D., 
\textit{Searching for gravitational-wave signals emitted by eccentric compact binaries using a non-eccentric template bank: implications for ground-based detectors}, 
Class. Quantum Grav. \textbf{26}, 045013 (2009). 
\href{https://doi.org/10.1088/0264-9381/26/4/045013}{DOI: 10.1088/0264-9381/26/4/045013}

%
\bibitem{Croce_2012}
Croce, R.P., Pierro, V., Postiglione, F., Principe, M., Pinto, I.M., 
\textit{Robust gravitational wave burst detection and source localization in a network of interferometers using cross-Wigner spectra}, 
Class. Quantum Grav. \textbf{29}, 045001 (2012).
\href{https://doi.org/10.1088/0264-9381/29/4/045001}{DOI: 10.1088/0264-9381/29/4/045001}

\bibitem{ArnoldMechanics} 
Arnold, V.I., 
\textit{Mathematical Methods of Classical Mechanics}, 
(Springer-Verlag, New York, 1989).
\href{https://doi.org/10.1007/978-1-4757-2063-1}{DOI: 10.1007/978-1-4757-2063-1}




\end{thebibliography}
\end{document}